\documentclass[prl,superscriptaddress,floatfix,nofootinbib, twocolumn,aps,longbibliography]{revtex4-2}

\usepackage{array}
\usepackage{graphicx,amssymb,amsmath,bm,dcolumn,xcolor,mathtools}
\usepackage[percent]{overpic} 
\usepackage{tikz}
\usepackage{capt-of}
\usepackage{caption}

\usepackage{subcaption}
\usepackage[colorlinks,linkcolor=black,citecolor=blue,urlcolor=blue]{hyperref}
\usepackage{threeparttable}
\usepackage{comment}
\usepackage{xfrac}
\usepackage{appendix}
\usepackage{enumitem}
\usepackage[normalem]{ulem}
\usepackage{soul}
\usepackage{multirow}
\usepackage{lipsum} 
\usepackage[export]{adjustbox}

\renewcommand{\thesection}{\arabic{section}}
\renewcommand{\thesubsection}{\thesection.\arabic{subsection}}
\renewcommand{\thesubsubsection}{\thesubsection.\arabic{subsubsection}}

\makeatletter
\def\@seccntformat#1{\@nameuse{fmt@#1}}
\def\fmt@section{SECTION~\thesection\ --\ }
\def\fmt@subsection{\thesubsection\ --\ }
\def\fmt@subsubsection{\thesubsubsection\ --\ }
\def\p@subsection{}       
\def\p@subsubsection{}    

\def\subsubsection{\@startsection{subsubsection}{3}{\z@}%
  {.6cm \@plus1ex \@minus .2ex}{.3cm}%
  {\normalfont\small\itshape\centering}}
\makeatother

\begin{document}

\title{Separating the Spin-Exchange Coupled Bloch Equations by Adiabatic Elimination}
\author{K. L. Wood}
\email{klwood2@asu.edu}
\affiliation{Department of Physics, Arizona State University, Tempe, AZ 85281, USA}
\author{W. A. Terrano}
\email{wterrano@asu.edu}
\affiliation{Department of Physics, Arizona State University, Tempe, AZ 85281, USA}
\date{September 2026}

\begin{abstract}
This paper describes a technique for separating the coupled Bloch equations when one ensemble equilibrates more rapidly than the other. There are no other restrictions on the validity of this approach, allowing a comprehensive treatment of non-linear interactions in spin-coupled ensembles. We derive a set of up to six self-interaction terms which encode all the effects of the faster-species altering the motion of a slower species in a manner akin to an effective field theory.  We do this in a way which is widely applicable, but with the specific case study of alkali-noble gas spin-exchange in mind. We use this description to explore these spin-coupled systems through a new, intuitive lens. This includes phenomena such as dark-time frequency drifts, three-species systems, and ``Alkali-Induced Radiation Damping'' as a super-radiant effect in co-magnetometers. 
\end{abstract}
\maketitle

\begin{figure}[b]
    \centering
    \begin{subfigure}{0.49\textwidth}
        \centering
        \includegraphics[width=\textwidth]{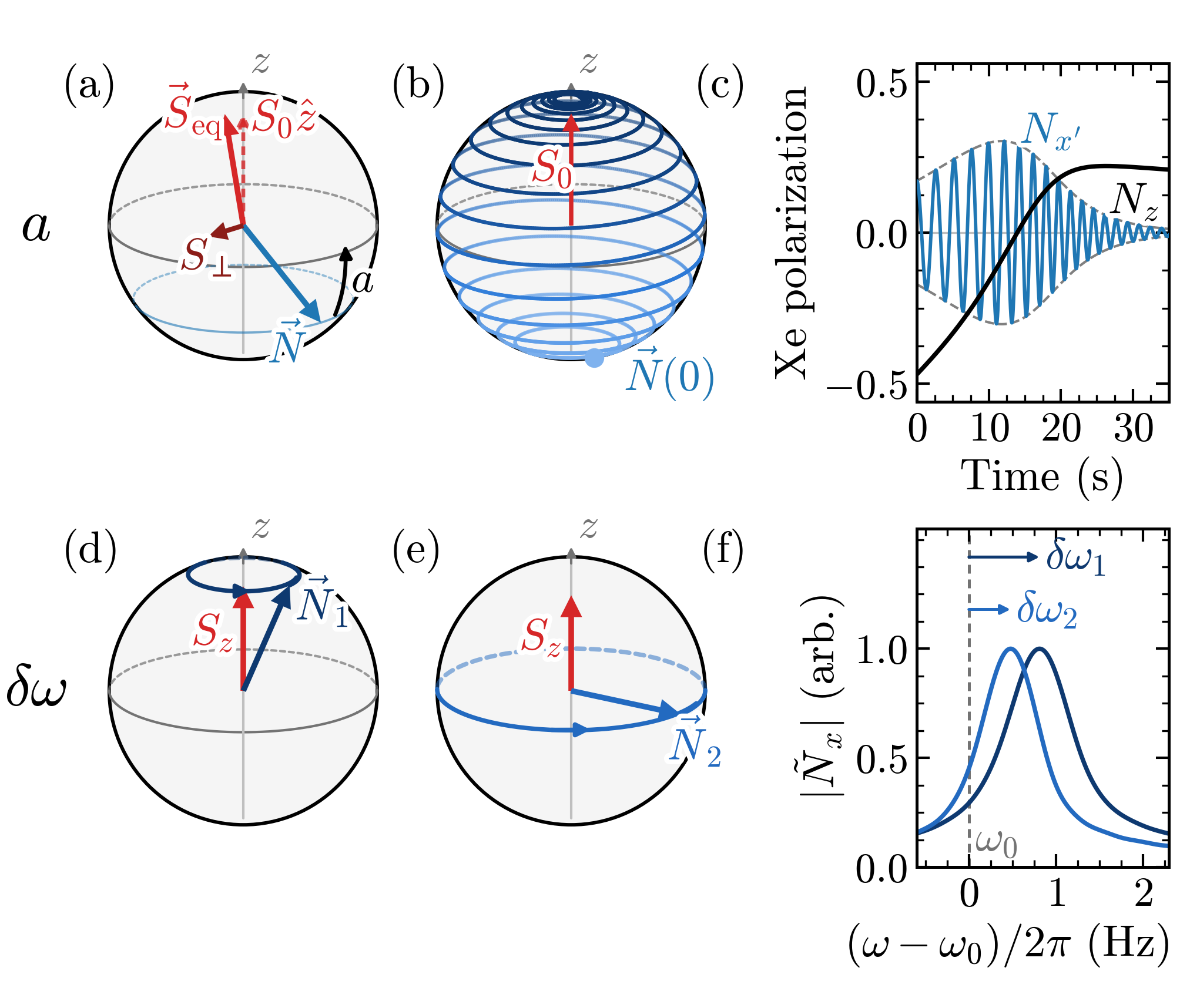}
    \end{subfigure}
    \caption{The core self-interactions $a, \delta \omega$ explained on the
Bloch sphere. \textbf{a)} The $a$ effective interaction is generated by the equilibrium
position of $\vec{S}$ getting a component $S_\perp$ transverse to $\vec{N}$ which torques $\vec{N}$
toward $\pm \hat{z}$ . \textbf{b,c)} This can drive spin-flips, as shown in the frame rotating at $\omega_0$. \textbf{d,e)} The
$\delta \omega$ interaction shifts the frequency of $\vec{N}$, and depends on both the
polarization of $N$ and its precession angle. \textbf{f)} $\vec{N}_1$ tipped $25^\circ$ from $\hat{z}$
 and $\vec{N}_2$ in the transverse plane precess at different
frequencies, $\omega_0 + \delta\omega_1$ and $\omega_0 + \delta\omega_2$.}
     \label{fig:components_explained}
\end{figure}

Coupled open quantum systems underpin numerous quantum  
sensing and information processing applications.  Analytical descriptions of such systems remain scarce, however, as non-unitary interactions complicate the use of standard techniques.

Analytic solutions prove to be valuable.  In the classic scenario of ensembles coupled by spin-exchange, seminal work \cite{Kornack2002} 
showed how to solve the coupled Bloch equations when transverse excitations are small, a solution which predicted the existence of a compensation point and which led directly to the 
development of the self-compensating co-magnetometer \cite{Kornack2005comagnetometer}.  In this work we show an alternative approach to separating the 
equations that is valid for arbitrary transverse spin components.

The approach taken here integrates out the faster degrees of freedom into effective interactions.  We show that even 
remarkably non-linear effects, such as the spontaneous spin flips shown in Figure \ref{fig:radiation_damping} (observed experimentally in a $\text{K}-{}^3\text{He}$ system \cite{Kornack2002}) can be 
described with a high degree of quantitative precision just in terms of effective interactions of a single ensemble. Our 
solutions also  predict that coupled ensembles should, under some circumstances, exhibit super-radiant effects and possibly 
even self-sustaining spin-precession in the absence of harmonic drive.  

Concretely, the coupled equations are simplified to a single set of equations 
entirely expressed in terms of the 
slower degrees of freedom, as shown in Equation \ref{xe_new_eom_intro}. These 
equations include 
additional effective interactions, simplifying computation and providing an 
intuitive construction capable of describing highly-non-linear, exotic phenomena. Our approach falls under the broad umbrella of ``Adiabatic Elimination'' \cite{azouit2016adiabatic, 
leregent2023heisenberg, Gonzalez_Ballestero_2024, Lugiato1984adiabatic, Haken1975adiabatic,haken1983synergetics}, although we 
discuss how to lift the adiabatic approximation, and show that the fast/slow time scales only need to be separated by factors 
of 10-30. 

The effective equation of motion for the slower species $\vec{N}$

\begin{equation} \label{xe_new_eom_intro}
\begin{aligned}
        \frac{d}{dt} N_z = & \left( a + \delta a\right) N_r^2 - \left(\Gamma_{N,1} + \delta \Gamma_{N,1}\right) N_z + R_z\\
        \frac{d}{dt} N_r = & -\left( a - \delta a\right) N_z N_r - \left(\Gamma_{N,2} + \delta \Gamma_{N,2}\right) N_r \\
        \frac{d}{dt} \phi = & \omega_N + \delta \omega \\
\end{aligned}
\end{equation}

 includes the addition of six new parameters $\delta \omega, \delta \Gamma_2, \delta \Gamma_1, R_z, a, \text{ and } \delta a$. In order, the first four account for shifts to the frequency, equilibrium and transverse and longitudinal decoherence. Two completely new effective interactions $a$ and $\delta a$ appear, which the drive exotic non-linear behavior.  Their meaning and functional form depend on the details of the couplings, as laid out in the rest of the paper.

In Section 1 we provide the mathematical framework and resulting master equations for two cases.  First we discuss the simplest case of a spin-coupled system and discuss the region of validity for the adiabatic approximation and approaches to lifting it.  We then cover the complete version, including a minimal non-unitary interaction between the ensembles. In Section 2, we apply this formalism to various interesting phenomena in coupled alkali-noble gas systems.

\section{The Spin-Coupled System and the Adiabatic Regime} \label{section-theory}

\subsection{Simple Adiabatic Elimination} \label{section-theory-simple}

When studying interacting spin ensembles where one species relaxes much faster than the other can evolve, we assert that the faster species is always in equilibrium, resulting in a simplified single-species equation of motion.

We begin by applying this concept to a simple system of interacting spin 1/2 species. Since these species are spin 1/2 particles, these can be described by the ensemble averaged polarization vectors $\vec{S}, \vec{N}$ whose unit length can be between 0 and 1, with $\vec{S}$ as the faster species and $\vec{N}$ as the slower species.

\begin{equation}
    \begin{aligned} \label{simple_full_eom}
    \frac{d}{dt} \vec{S} = & (\omega_S \hat{z} + \lambda_N \vec{N}) \times \vec{S} - \Gamma_S \left( \vec{S} - S_{0}\hat{z}\right) \\
        \frac{d}{dt} \vec{N} = & (\omega_N \hat{z} + \lambda_S \vec{S}) \times \vec{N} - \Gamma_N \vec{N}
    \end{aligned}
\end{equation}

where $\lambda_S$ and $\lambda_N$ are the couplings between $\vec{N}$ and $\vec{S}$, and $\Gamma_S$ and $\Gamma_N$ are their uniform decay rates of each of the respective systems, and $\omega_S$, $\omega_N$ are there oscillation rates about the shared quantization axis $\hat{z}$. $S_0$ is the equilibrium position of $\vec{S}$, which could be either a thermal equilibrium or the result of external driving such as optical pumping. We do not include a term like $N_0$ because we assume no external pumping of $\vec{N}$.

If the relaxation rate of the faster species $S$ is much larger than the characteristic rate of the slower species $N$, i.e $\Gamma_S^2 \gg \Gamma_N^2 + |\omega_N \hat{z} + \lambda_S \vec{S}|^2$, then we are empowered to make the useful assumption that $\vec{S}$ spends almost all of its time in an equilibrium set by $\vec{N}$ and given by Equation \ref{simple_eq}, which is found by setting $d\vec{S}/dt=0$ in Equation \ref{simple_full_eom}:

\begin{equation} \label{simple_eq}
    \begin{aligned}
        & \vec{S}_{eq}(\vec{N}) = S_0 \hat{z} + \frac{S_0}{\Gamma_S^2 + \lambda_N^2 N_r^2 + (\omega_S+\lambda_N N_z)^2} \\
        &\quad \cdot \left( -\lambda_N^2 N_r^2\hat{z} + \lambda_N (\omega_S + \lambda_N N_z) \vec{N_r} - \lambda_N \Gamma_S (\hat{z} \times \vec{N}_r) \right)
    \end{aligned}
\end{equation}

This can be plugged back into Equation \ref{simple_full_eom} to obtain a full effective equation of motion:

\begin{equation}
    \begin{aligned}
        \frac{d}{dt} N_z = & \frac{\lambda_S \lambda_N S_0 \Gamma_S}{\Gamma_S^2 + \lambda_N^2 N_r^2 + (\omega_S+\lambda_N N_z)^2} N_r^2 - \Gamma_N N _z \\
        \frac{d}{dt} N_r = & -\frac{\lambda_S \lambda_N S_0 \Gamma_S}{\Gamma_S^2 + \lambda_N^2 N_r^2 + (\omega_S+\lambda_N N_z)^2} N_z N_r - \Gamma_N N_r \\
        \frac{d}{dt} \phi = & \omega_N + \lambda_S S_0 - \frac{\lambda_S \lambda_N S_0}{\Gamma_S^2 + \lambda_N^2 N_r^2 + (\omega_S+\lambda_N N_z)^2} \\ & \cdot \left( \lambda_N N_r^2 + (\omega_S + \lambda_N N_z) N_z \right)
    \end{aligned}
\end{equation}

We may classify this effective spin motion utilizing two parameters, $a(N_z, N_r)$ and $\delta\omega(N_z, N_r)$, defined by Equation \ref{simple_aomega}  and representing the two distinct effects of $\vec{S}$ onto $\vec{N}$. The term $a$ is related to radiation damping, and is proportional to the component of $S_{eq}$ which is perpendicular to both  $\vec{N}$ and $\hat{z}$. This creates an effective shift to the rotation axis of $\vec{N}$, causing it to either align or anti-align with $\hat{z}$, depending on the sign of $a$. Meanwhile, $\delta \omega$ gains contributions from the other two perpendicular components of $S_{eq}$ aligned with $\hat{z}$ and $\vec{N}_r$ respectively.

\begin{equation}
    \begin{aligned} \label{simple_motion}
        \frac{d}{dt} N_z = & a(\vec{N})N_r^2 - \Gamma_N N _z \\
        \frac{d}{dt} N_r = & -a(\vec{N}) N_z N_r - \Gamma_N N_r \\
        \frac{d}{dt} \phi = & \omega_N + \delta \omega(\vec{N}) \\
    \end{aligned}
\end{equation}

While generically the couplings depend on $N_z, N_r$, 
making them less traditional, this categorization 
of physical effects remains intuitively useful as it 
stems directly from the possible orientations of $\vec{S}$ relative to $\vec{N}$ and $\hat{z}$. 

In the case at hand, the values of $a$ and $\delta_\omega$ are given by

\begin{equation}
    \begin{aligned} \label{simple_aomega}
        a = & \frac{\lambda_S \lambda_N S_0 \Gamma_S}{\Gamma_S^2 + \lambda_N^2 N_r^2 + (\omega_S+\lambda_N N_z)^2} \\
        & \approx  \frac{\lambda_S \lambda_N S_0 \Gamma_S}{\Gamma_S^2 + \omega_S^2}\left( 1-\frac{2\omega_S}{\Gamma_S^2 + \omega_S^2 } \lambda_N N_z\right) + \mathcal{O}(\lambda^4)\\
         \delta \omega = & \lambda_S S_0  - \frac{\lambda_S \lambda_N S_0 \left( \lambda_N N_r^2 + (\omega_S + \lambda_N N_z) N_z \right)}{\Gamma_S^2 + \lambda_N^2 N_r^2 + (\omega_S+\lambda_N N_z)^2} \\
        & \approx \lambda_S S_0 - \frac{\lambda_S \lambda_N S_0\, \omega_S N_z}{\Gamma_S^2 + \omega_S^2} \\ & - \lambda_S \lambda_N^2 S_0 \left( \frac{N_r^2}{\Gamma_S^2 + \omega_S^2} + \frac{(\Gamma_S^2 - \omega_S^2) N_z^2}{(\Gamma_S^2 + \omega_S^2)^2} \right) + \mathcal{O}(\lambda^4).
    \end{aligned}
\end{equation}
Furthermore, in the weak-coupling limit of $|\lambda_N \vec{N}| << \sqrt{\omega_S^2 + \Gamma_S^2}$, these terms become constant, turning into simple and traditional shifts.

\subsection{Lifting the Adiabatic Approximation} \label{adiabatic-lifting}
Its important to fully understand the limits of the adiabatic regime and how far it can be trusted for different systems. Not only can we expand in this approximation, but the ability to decompose the effect into $a, \delta \omega$ remains robust for small departures. To first order in lifting the adiabatic approximation, $\vec{S}$ is no longer in equilibrium with $\vec{N}$, but its first-derivative still is \cite{haken1983synergetics}. We may write $\vec{S}$ as its equilibrium plus a small shift $\delta \vec{S}$, and then solve for $\delta \vec{S}$:

\begin{equation} \label{adiabatic_expansion}
\begin{aligned}
    & \vec{S}(t) =  \vec{S}_{eq} (\vec{N} (t)) + \delta  \vec{S}(t)
   \\  & \frac{d}{dt} \delta\vec{S}(t) =  - \Gamma_S\delta\vec{S}(t) + \left( \omega_S\hat{z} + \lambda_N\vec{N}\right) \times \delta\vec{S}(t)
   \\ & -\frac{\partial \vec{S_{eq}}}{\partial \vec{N}} \cdot \frac{d\vec{N} (t)}{dt}
\end{aligned}
\end{equation} 

\begin{equation}
    \delta \vec{S}(t)_i =  (-\Gamma_S + (\omega_S\hat{z} + \lambda_N\vec{N})\times)^{-1}_{ij} \cdot \frac{\partial \vec{S}_{eq}}{\partial \vec{N}}_{jk} \cdot \frac{d\vec{N} (t)}{dt}_k
\end{equation}

We see that $\vec{S}$ will lag behind its equilibrium by an amount determined by a linear operation of $d \vec{N} / dt$. We can write the resulting parameter shifts to first order in $\lambda_N$ as follows:

\begin{figure}[t]
    \centering
    \begin{subfigure}{0.48\textwidth}
        \centering
        \includegraphics[width=\textwidth]{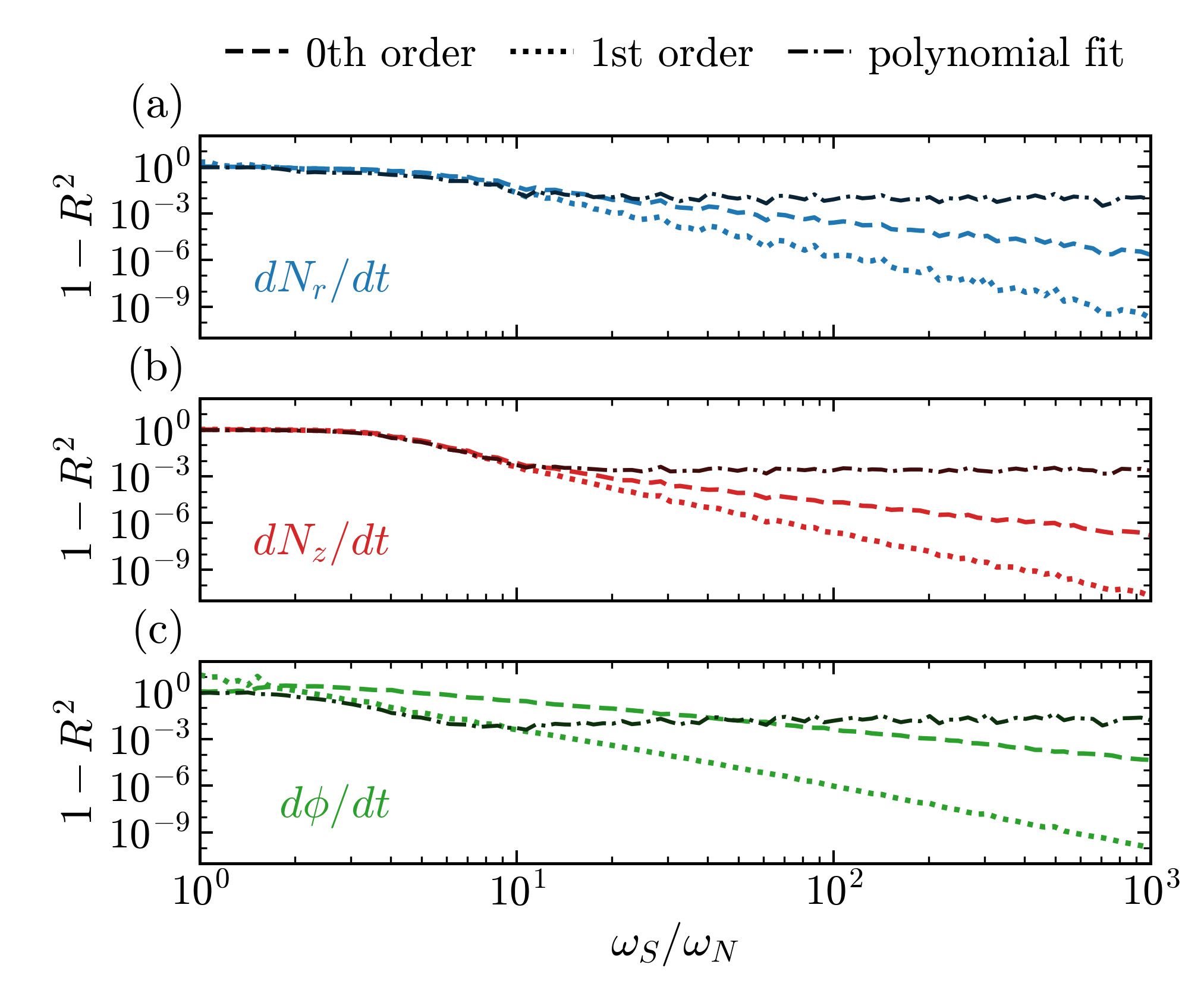}
    \end{subfigure}
    \caption{We test the accuracy of the adiabatic regime versus a full simulation at several orders of timescale separation. 500 dynamic simulations between $\vec{S}$, $\vec{N}$ are performed for each of 100 different timescale ratios, with $\vec{N}$ starting from a randomized initial condition and $\vec{S}$ starting at its corresponding equilibrium position. This is compared to the adiabatic approximation at leading order and first-order via the ratio of residuals $1-R^2$. Additionally, we polynomial fit the aggregated data of $d\vec{N}/dt$ to $N_r, N_z$ up to 4th degree. We see that the adiabatic regime begins to hit `usable' accuracy levels at around $\omega_S / \omega_N \sim 10$ and is reliably sub-percent by $\omega_S / \omega_N \sim 40$.}
     \label{fig:adiabatic_accuracy}
\end{figure}

\begin{equation}\label{eq:adcorr}
\begin{aligned}
    & a \rightarrow  a + \frac{\lambda_S \lambda_N S_0 \left( 2\Gamma_S \omega_S \omega_N + (\Gamma_S^2 - \omega_S^2)\Gamma_{N,2}\right)}{(\Gamma_S^2+\omega_S^2)^2} \\
       & \delta\omega \rightarrow \delta\omega - \frac{\lambda_S \lambda_N S_0 \left( (\omega_S^2 - \Gamma_S^2)\,\omega_N + 2\Gamma_S \omega_S \Gamma_{N,2} \right)}{(\Gamma_S^2+\omega_S^2)^2}\, N_z
\end{aligned}
\end{equation}

This is the same as substituting $\omega_S \rightarrow \omega_S - \omega_N$ and $\Gamma_S \rightarrow \Gamma_S - \Gamma_{N,2}$ (at first order in $\lambda_N$). This is because only relative rotation and relative relaxation is actually seen by the rubidium. Note that this substitution only works in the limit of equal longitudinal and transverse relaxation for rubidium. For the general case of $\Gamma_{S,1} \neq \Gamma_{S,2}$, see Appendix \ref{app-t1t2}.

The corrections in Eq. \ref{eq:adcorr} are suppressed by $\omega_N / \sqrt{\Gamma_S^2 + \omega_S^2}$ and $\Gamma_N / \sqrt{\Gamma_S^2 + \omega_S^2}$ compared to Eq \ref{simple_aomega}. These are the same timescale ratios we discussed at the beginning of Section \ref{section-theory}, confirming our reasoning and giving us the region of validity for the adiabatic approximation. Though notice that even as we expand in the adiabatic approximation, we are still able to describe the motion via effective interactions which can be framed as effective shifts to the intuitive parameters $a, \delta \omega$ which we have already defined.

In order to understand what happens between the adiabatic and non-adiabatic limits, we bulk-run fifty thousand simulations of the full $\vec{S}+\vec{N}$ dynamics, split up between 100 different timescale ratios ranging from $\omega_S = 1 \omega_N$ to $\omega_S = 1000\omega_N$. For simplicity, we set $\Gamma_{S,N} = 0.1 \cdot \omega_{S,N}$, $\lambda_S = 2 \omega_N$, $\lambda_N = 2 \omega_S$, which ensures that the timescales of the terms within individual equations of motion remain similar as $\omega_S / \omega_N$ is varied. Each simulation has a random initial state for $\vec{N}$, and $\vec{S}$ is set to begin in its $\vec{N}$ dependent equilibrium.

The compare the simulated data to the leading order adiabatic prediction, the first order adiabatic prediction, and also by representing $a(N_r, N_z), \delta\omega(N_r,N_z)$ as polynomial functions of $N_r$, $N_z$ to fourth order, which is attained by fitting to the 500 simulations at that timescale. The Coefficient of Determination $R^2 = 1 - \nu_{\text{Fit}}/\nu_{\text{Total}}$, where $\nu_{Fit}$ is the variance of the residual after fitting, and $\nu_{Total}$ is the variance of all the data. $R^2=1$ would mean a perfect fit, and $R^2=0$ would be no better than just guessing the mean. The results are shown in Figure \ref{fig:adiabatic_accuracy}. 

For this set of simulation values, the adiabatic approximation becomes quite good for $\omega_S/\omega_N \geq 20$. While its overall predictive power slowly decreases with $\omega_S/\omega_N$, the adiabatic regime still maintains a bit of overall predictive power down to fairly low timescale ratios, with the $1-R^2$ score reaching $0.1$ at a ratio of roughly $\sim 5$. This includes possible adiabatic corrections up to first order, with further-order corrections involving the addition of higher-order terms like $d^2 \vec{N}/dt^2$ to the equation of motion. The polynomial fit typically under-performs compared to the exact result, likely because we use $\lambda_N / \omega_S = 2$ in this simulation, making it hard to represent the interactions with a simple polynomial. For similar reasons, we would also expect for the adiabatic fit to perform better in general within the small interaction regime, though this is more-so because the difference between the adiabatic and non-adiabatic motion also gets smaller as interaction strength gets weaker.

\subsection{Non-Unitary Couplings} \label{section-nonunitary}
Most spin ensembles have non-unitary couplings beyond standard decay. The most common example is a spin-conserving interaction where individual particles exchange angular momentum at a given rate $r_N [S] = r_S [N]$.
\begin{equation} \label{eq-nonunitary}
    \begin{aligned}
    \frac{d}{dt} \vec{S} = & (\omega_S \hat{z} + \lambda_N \vec{N}) \times \vec{S} - \Gamma_S \left( \vec{S} - S_{0}\hat{z}\right) + r_N \vec{N} \\
        \frac{d}{dt} \vec{N} = & (\omega_N \hat{z} + \lambda_S \vec{S}) \times \vec{N} - \Gamma_N \vec{N}+ r_S \vec{S}
    \end{aligned}
\end{equation}
Since we are working in units of polarization rather than overall magnitude, these interaction rates $r_S, r_N$ are scaled such that $r_S / r_N = \lambda_S / \lambda_N = [S] / [N]$. Using this new equation of motion, we may integrate out the rubidium as done in Section \ref{section-theory-simple}, and arrive at Equation \ref{xe_new_eom_intro} with the following parameters:

\begin{widetext}
\begin{equation} \label{rbxe_parameters}
\begin{aligned}
& a(\vec{N}) = \frac{\lambda_S \left( \lambda_N \Gamma_S S_0 - \omega_S r_N \right)}{\Gamma_{\text{Char}}^2} \\
& \delta a(\vec{N}) = 0 \\
& \delta \omega(\vec{N}) = \lambda_S S_0 \left( 1 - \frac{\lambda_N^2 N_r^2 + \lambda_N (\omega_S + \lambda_N N_z) N_z}{\Gamma_{\text{Char}}^2} \right) - \frac{r_S \lambda_N \Gamma_S S_0}{\Gamma_{\text{Char}}^2} + \frac{r_N \omega_S}{\Gamma_{\text{Char}}^2} \left( \frac{\lambda_S (\omega_S N_z + \lambda_N N^2)}{\Gamma_S} + r_S \right) \\
& R_z(\vec{N}) = r_S S_0 \left( 1 - \frac{\lambda_N^2 N_r^2}{\Gamma_{\text{Char}}^2} \right) + \frac{r_S r_N \left( \Gamma_S^2 N_z + (\omega_S + \lambda_N N_z)(\omega_S N_z + \lambda_N N^2) \right)}{\Gamma_S \Gamma_{\text{Char}}^2} \\
& \delta \Gamma_{N,1}(\vec{N}) = 0 \\
& \delta\Gamma_{N,2}(\vec{N}) = -\frac{r_S S_0\, \lambda_N (\omega_S + \lambda_N N_z)}{\Gamma_{\text{Char}}^2} - \frac{r_S r_N \left( \Gamma_S^2 + \lambda_N (\omega_S N_z + \lambda_N N^2) \right)}{\Gamma_S \Gamma_{\text{Char}}^2} \\
& \left( \Gamma_{\text{Char}}^2 = \Gamma_S^2 + \lambda_N^2 N_r^2 + (\omega_S + \lambda_N N_z)^2, \quad N^2 = N_r^2 + N_z^2 \right)
\end{aligned}
\end{equation}
\end{widetext}

where we now have four parameters that categorize the motion of the xenon. The first two, $a, \delta \omega$ we are already familiar with, and have the same intuition as before. The other two terms $R_z, \delta \Gamma_{N,2}$ are due to the new interaction term we included and are proportional to $r_S$. $R_z$ serves to pump along $S_0$, meanwhile $\delta \Gamma_{N,2}$ serves to either strengthen or weaken decoherence, due to the component of rubidium which is both perpendicular to $\hat{z}$ and parallel to $\vec{N_r}$. Once again, in the limit of small coupling parameters ($\lambda_S, \lambda_N, r_S, r_N$) these parameters become constant.

Notice how there are still two parameters $\delta a, \delta \Gamma_{N,1}$ fixed to zero. For $\delta \Gamma_{N,1}$, this is a bookkeeping choice, since we can technically move some of terms from $R_z$ which are proportional to $N_z$ over to this term. We include $\delta \Gamma_{N,1}$ explicitly, to account for shifts that arise when $T_1 \neq T_2$, specifically the ones that have a symmetric analogy to $\delta \Gamma_{N,2}$. Likewise $\delta a$ also becomes non-zero in the general case of $T_1 \neq T_2$, which we treat in Appendix \ref{app-t1t2}.

\section{Applications}

We utilize the adiabatic description developed in the 
previous section to describe various phenomena in 
coupled alkali-noble gas systems.
These examples demonstrate the power and analytic 
reach of adiabatic elimination in this context. Some 
of these effects are already known, but here we are 
able to treat them in a succinct and tractable 
fashion, while maintaining a high degree of quantitative accuracy.

Section \ref{section-rbxe-intro} summarizes the $^{87}\text{Rb}-^{129}\text{Xe}$ system and maps its parameters on to the equations of Section 1. Section \ref{section-radiation-damping} covers its ability to model spontaneous spin-flips accurately, and predicts conditions of super-radiance.  Section \ref{section-dark-motion} covers induced frequency shifts in the absence of external pumping. Section \ref{section-xehe-interaction} covers effective nuclear-nuclear interactions in co-magnetometers.

\subsection{The $^{87}\text{Rb}-^{129}\text{Xe}$ Spin-Coupled System} \label{section-rbxe-intro}

We now turn to the behavior of alkali-noble gas systems, using Rb-Xe for concreteness. This system is suited to an adiabatic description, as the rubidium electron moves rapidly compared to nuclear spins such as xenon. Moreover, the primary interaction between $^{87}\text{Rb}$ and $^{129}\text{Xe}$ is spin-exchange, which is a spin-dot-spin coupling plus a non-unitary interaction exactly of the form we discussed in Section \ref{section-nonunitary} \cite{Walker_1997, Appelt1998theory, Schaefer_1989, Ma_2011}.

In order for the adiabatic approximation to be valid for this system, we must see that both the Larmor precession and decoherence rates of xenon are both much smaller than the characteristic rate of rubidium $\sqrt{\Gamma_S^2 + \omega_S^2}$. In the case of Larmor precession, the comparison is obvious as $Q(P) \cdot \gamma_{Xe} / \gamma_e \leq 2.5 \cdot 10^{-3}$, where $Q(P)$ is the slowing down factor of the rubidium vapor \cite{Appelt1998theory, Happer1977spinexchangedecay}. Rubidium decay rates vary depending on the system, but xenon-rubidium spin destruction is frequently the dominant source, which is around $4\, \text{kHz}$ for $2 \, \text{kPa}$ of xenon \cite{nelson2001xerbdestruction}. In order for this rate to be comparable to xenon motion, we would have to be operating under magnetic fields of around $0.5$ gauss, but typically nuclear co-magnetometers operate at about two orders of magnitude lower, i.e $\sim 1\, \mu T$ \cite{limes2018comagnetometry, Sachdeva2019, Thrasher2019, Korver2015}. This puts us well within regime of validity for the adiabatic approximation, especially when comparing to the elementary tests covered in Section \ref{adiabatic-lifting} and Figure \ref{fig:adiabatic_accuracy}.

The full equation of motion for rubidium can be written as follows:
\begin{equation} \label{rb_eom}
\begin{aligned}
& \frac{d}{dt} \left( Q(|\vec{S}|) \vec{S}\right) = - \overleftrightarrow{\Gamma_S^{\text{(Rb)}}} \cdot \vec{S}\\ & + \gamma_e \left( \vec{B} - \frac{1}{3}\kappa_{\text{RbXe}} \mu_0 \hbar \gamma_{\text{Xe}} [\text{Xe}] \vec{N}\right) \times \vec{S}\\ & - \Gamma_P \left( \vec{S} - \hat{z}\right)  - \langle \sigma \nu \rangle_{\text{RbXe}} [\text{Xe}] \left( \vec{S} - \vec{N}\right)
\end{aligned}
\end{equation}
This includes the rubidium slowing down factor $Q(P)$, its decay channels $\Gamma_S^{\text{(Rb)}}$ and $\Gamma_F^{\text{(Rb)}}$, its optical pumping strength $\Gamma_P$, and its interactions with the xenon polarization $\vec{N}$, characterized by $\kappa_{\text{RbXe}}$ and $ \langle \sigma \nu \rangle_{\text{RbXe}}$. Note that we solve for the equilibrium with $Q(|\vec{S}|)$ still on the left hand side, and so the rates on the right-hand side will be 4-6 times larger than observed rubidium motion. This is the most accurate approach, given that $Q(|\vec{S}|)$ could be dynamic, but would complicate lifting the approximation as in Section \ref{adiabatic-lifting}. \footnote{Note that there is technically an additional term for this equation: - $Q(|\vec{S}|)\overleftrightarrow{\Gamma_F^{\text{(Rb)}}} \cdot  \vec{S}$, due to van der Waals molecules \cite{Walker_1997} and results in the decay of the total $\vec{F} = \vec{S} + \vec{I}$ spin of the rubidium atom rather than just the $\vec{S}$ spin of the electron and thus attains a non-linear polarization dependence in the form of $Q(|\vec{S}|)$. We implicitly assume here that the F decay is sufficiently homogeneous that it can be grouped with the S decay term, which is accurate for most systems we are concerned with.}

Similarly, we may write the xenon equation of motion as follows:

\begin{equation}
\begin{aligned} \label{xe_complex_eom}
& \frac{d}{dt} \vec{N} = - \overleftrightarrow{\Gamma_S^{\text{(Xe)}}} \cdot \vec{N} \\ &+ \gamma_{\text{Xe}} \left( \vec{B} - \frac{1}{3}\kappa_{\text{RbXe}} \mu_0 \hbar \gamma_e [\text{Rb}] \vec{S} \right) \times \vec{N}  \\ & + \langle \sigma \nu \rangle_{\text{RbXe}} [\text{Rb}] \left( \vec{S} - \vec{N}\right)
\end{aligned}
\end{equation}

These equations can easily be re-written into the form of Eqn \ref{eq-nonunitary}. The exact forms of these substitutions are given in Table \ref{tab:wide_parameters} below. For our system with a positive magnetic field, $\omega_N > 0$ and $\lambda_N, \lambda_S < 0$. 

This new spin-coupled formulation makes the following assumptions that, while not strictly necessary, serve to simplify the theoretical computations made in this section.

\begin{itemize}
    \item The alkali F-manifold sufficiently maintains a spin-temperature distribution.
    \item Pump beam is aligned with the applied magnetic field, which we define as the z axis. This is a common situation in $^{87}\text{Rb}-^{129}\text{Xe}$ systems.
    \item $T_1 = T_2$ for both $^{87}\text{Rb}$ and $^{129}\text{Xe}$. In the appendix, we lift this assumption. 
    \item The rubidium is uniformly pumped i.e $\Gamma_P$ is the same throughout the cell to good approximation.
\end{itemize}

\onecolumngrid
\vspace{\columnsep}
\begin{center}

    \renewcommand{\arraystretch}{1.25}
    \begin{tabular}{l c c c c l}
        \hline\hline
        Parameter & Symbol & Expression / Notes & Simulation Value & Units & Citation \\
        \hline
        Fast-species (Rb) decay rate & $\Gamma_S$ & $\Gamma_S^{\text{(Rb)}} + \Gamma_r^{\text{(Rb)}} + \Gamma_P$ & 29.6 & kHz \\
        Slow-species (Xe) decay rate & $\Gamma_N$ & $\Gamma_S^{\text{(Xe)}} + \Gamma_r^{\text{(Xe)}}$ & 30 & mHz\\
        Fast-species (Rb) precession rate & $\omega_S$ & $\gamma_{e}\, B_0$ & $2\pi\cdot 28.0$ & kHz \\
        Slow-species (Xe) precession rate & $\omega_N$ & $\gamma_{\text{Xe}}\, B_0$ & $2\pi\cdot 11.78$ & Hz \\
        Field-like coupling ($N$ on $S$) & $\lambda_N$ & $ -\frac{1}{3}\kappa_{\text{RbXe}} \hbar \mu_0 \gamma_{\text{Xe}}\gamma_{\text{Rb}}[\text{Xe}]$ & $\sim -2\pi\cdot 23.3$ & kHz \\
        Field-like coupling ($S$ on $N$) & $\lambda_S$ & $ -\frac{1 }{3}\kappa_{\text{RbXe}} \hbar \mu_0 \gamma_{\text{Xe}}\gamma_{\text{Rb}}[\text{Rb}]$ & $\sim -2\pi\cdot 0.59$ & Hz \\
        Pump-like coupling ($N$ on $S$) & $r_N$ & $\langle \sigma \nu \rangle_{\text{RbXe}} [\text{Xe}]$ & 197 & Hz\\
        Pump-like coupling ($S$ on $N$) & $r_S$ & $\langle \sigma \nu \rangle_{\text{RbXe}} [\text{Rb}]$ & 5 & mHz \\
        Fast-species (Rb) pumped polarization & $S_0$ & $\Gamma_P / \Gamma_S$ & 0.88 & 1\\
        \hline
        Rubidium effective pump rate & $\Gamma_P$ & n/a & 26 & kHz\\
        Xenon S decay rate & $\Gamma_S^{\text{(Xe)}}$& n/a & 25 & mHz \\
        Rubidium S decay rate & $\Gamma_S^{\text{(Rb)}}$& n/a & 3.4 & kHz \\
        Field-like spin-exchange coefficient & $\kappa_{\text{RbXe}}$ & n/a & 518 & 1 & \cite{Nahlawi2019kappa}\\
        Pump-like spin-exchange cross-section & $\langle \sigma \nu \rangle_{\text{RbXe}}$ & n/a & $4.02 \cdot 10^{-22}$ & m$^3 \cdot$ Hz & \cite{song2021xerbexchange}\\
        Magnetic field applied & $B_0$ & n/a & $1$ & $\mu$T \\ 
        Xenon gyromagnetic ratio & $\gamma_{\text{Xe}}$ & n/a & $2\pi \cdot 11.777$ & rad$\cdot$s$^{-1}\cdot\mu$T$^{-1}$ \\
        Electron gyromagnetic ratio & $\gamma_{e}$ & n/a & $2\pi \cdot 28{,}000$ & rad$\cdot$s$^{-1}\cdot\mu$T$^{-1}$\\
        Xenon number density & $[\text{Xe}]$ & (2kPa @ room temp) & $4.9 \cdot 10^{23}$ & m$^{-3}$ \\
        Rubidium number density & $[\text{Rb}]$ & (@ 385 K) & $1.25 \cdot 10^{19}$ & m$^{-3}$ & \cite{Alcock1984vaporpressure}\\
        \hline\hline
    \end{tabular}
    \captionof{table}{Key parameters of the coupled $^{87}\text{Rb}-^{129}\text{Xe}$ system, taking $\Gamma_N = \Gamma_{N,2} = \Gamma_{N,1}$. The upper block lists the effective parameters of the reduced equations of motion in the generic notation used there. The lower block lists the underlying physical quantities. Here $S$ denotes the fast (rubidium) species and $N$ the slow (xenon) species.}
    \label{tab:wide_parameters}
\end{center}
\vspace{\columnsep}
\twocolumngrid

\subsection{Super-radiance and spontaneous spin precession} \label{section-radiation-damping}
\begin{figure}[t]
    \centering
    \begin{subfigure}{0.48\textwidth}
        \centering
        \includegraphics[trim=0.15cm 0 0cm 0, clip,width=\textwidth]{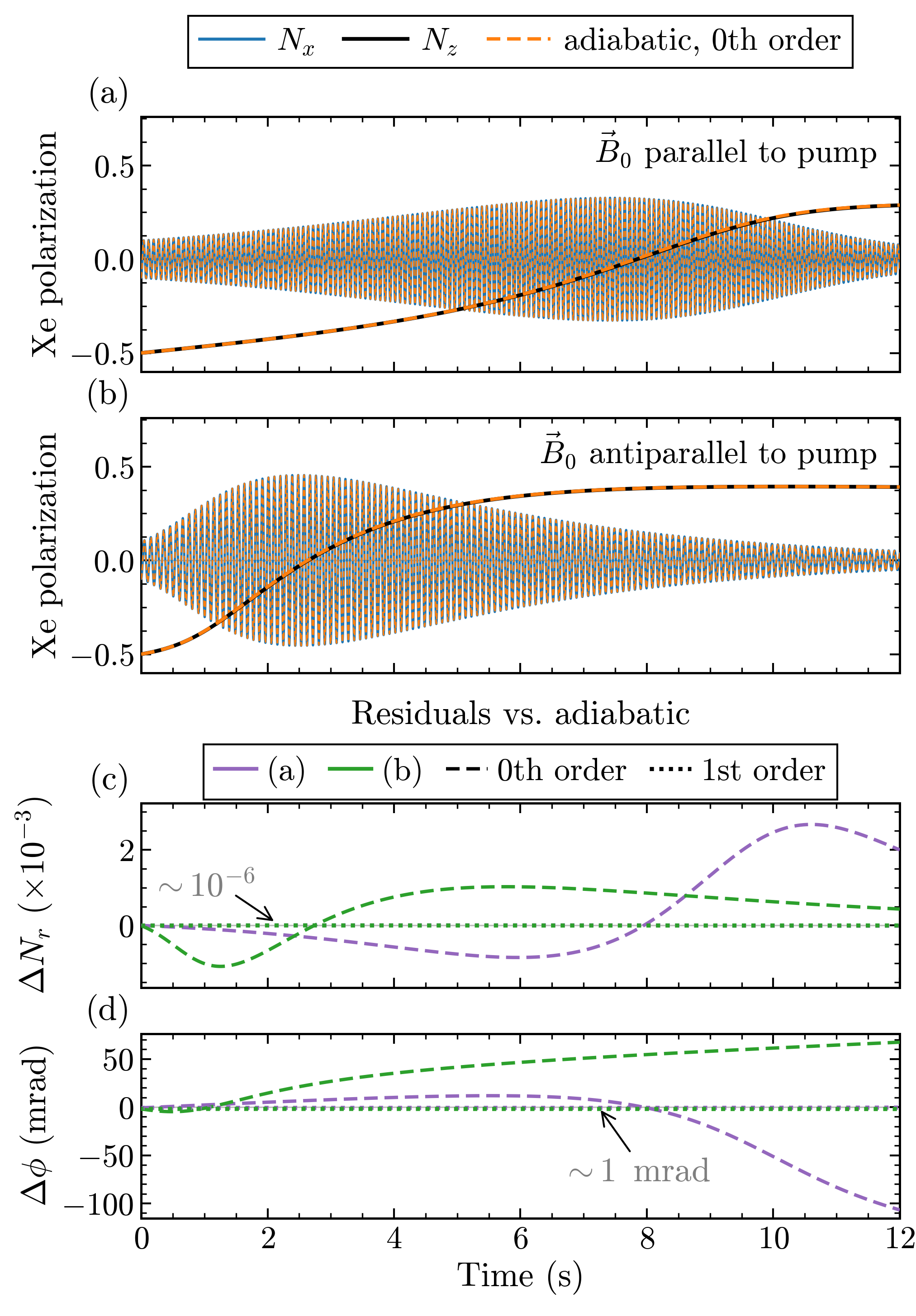}
    \end{subfigure}
    \caption{We simulate radiation damping between Rb and Xe with two different alignments of the magnetic field and pumping direction, to observe the effect of the $N_z$ term in Equation \ref{a_radiation_damping}. The leading-order adiabatic prediction agrees well with simulation, with transverse amplitude predicted to the sub-percent level, and the phase drifting by $\sim 100 \, \text{mrad}$ near the end. The first-order adiabatic prediction performs even better, modeling the transverse amplitude to better than one part in ten thousand, and the phase drifting on the mrad scale.}
     \label{fig:radiation_damping}
\end{figure}

The most exotic, and regularly misunderstood, effects 
in coupled spin-ensembles come the `a' terms.  
Phenomenologically, it produces a``decay'' of the 
nuclear spins but unlike a standard homogeneous decay, 
it involves a rotation of the transverse spin into the 
longitudinal direction.  This is analogous to 
radiation damping but due to alkali back-action \cite{Bloembergen1954radiationdamping,szoke1959radiation, krishnan2013radiation, wang2019radiation}, and 
its description falls naturally out of the adiabatic 
analysis. 

The `a' term induces a rotation between $N_r$ and 
$N_z$, with a rotation speed directly proportional to 
$N_r$. One of the most visible examples of this is a 
small transverse excitation inducing a spin flip from 
$-\hat{z}$ to $+\hat{z}$. Unlike classical radiation 
damping, the speed throughout this spin-flip can vary 
as determined by Equation \ref{a_radiation_damping}, 
reaching a peak as it passes through the transverse 
plane and back into the z direction, anti-aligned with 
its starting position. We compare the adiabatic prediction to a full simulation of an alkali-induced spin-flip in Figure \ref{fig:radiation_damping}, and observe remarkable agreement.

\begin{figure}[t]
    \centering
    \includegraphics[trim=0.12cm 0.1cm 0.50cm 0, clip, width=\linewidth]{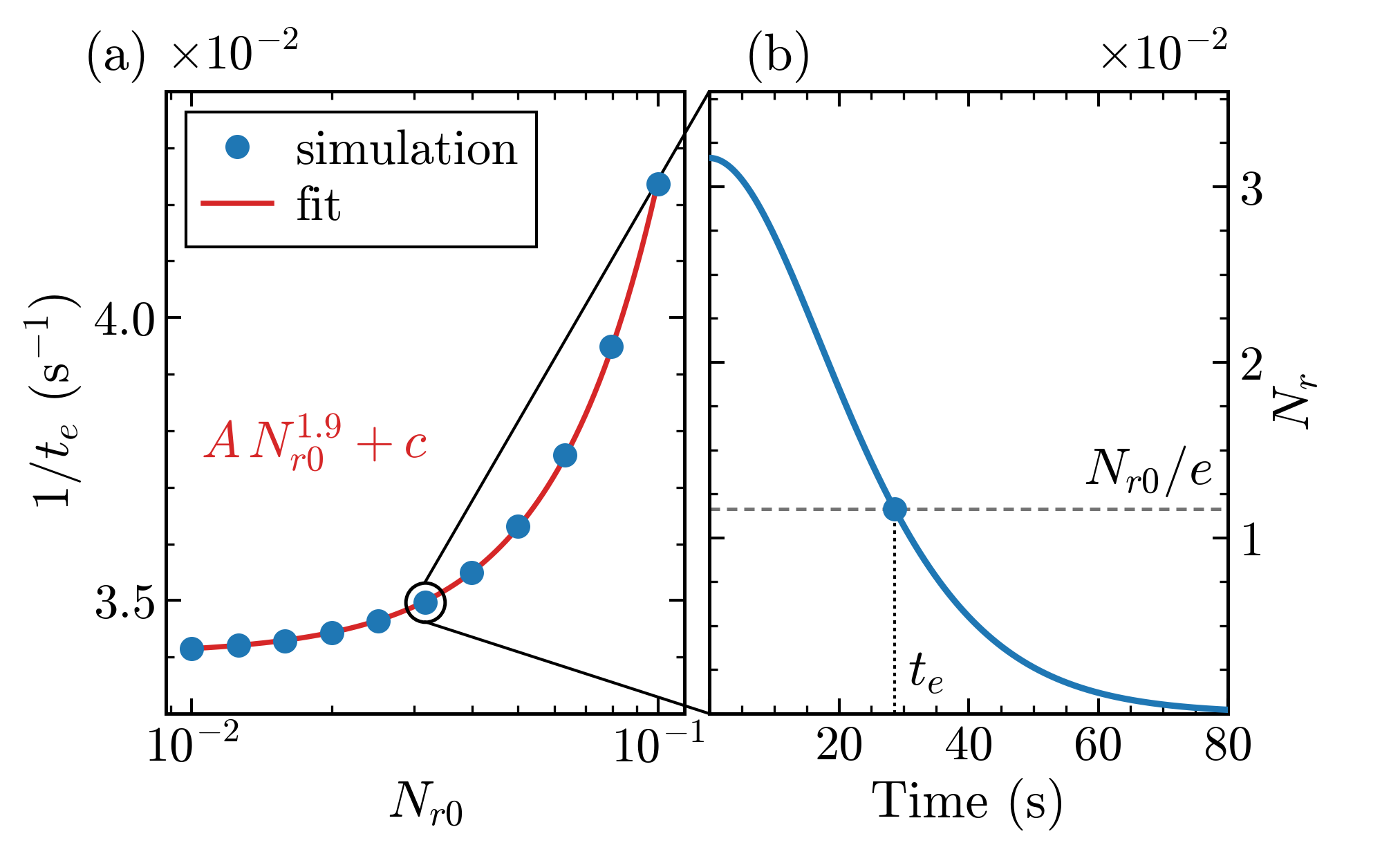}
    \label{fig:panel_a}
    \caption{\textbf{(a)} Effective Decay Rate 
    (1/time to one e-fold) starting from the super-radiant point $N_z = -\Gamma_{N,2}/a$. Scales like $\sim N_{r0}^{1.9}$ above its offset. \textbf{(b)} A single simulation run, with the horizontal bar indicating the first e-fold of decay.}
    \label{fig:superradiant}
\end{figure}

The induced transverse decay is super-radiant, as can be read off from Eqn \ref{simple_motion}, for instance by considering an effective transverse decay term $\Gamma_{N,2}^* = \Gamma_{N,2} + aN_z$. This shift scales with the xenon density ($a \propto \lambda_S \lambda_N \propto [\text{Rb}][\text{Xe}]$), which is the condition for Dicke super-radiance \cite{Dicke1954Superradiance, GROSS1982SuperradianceEssay}. Figure \ref{fig:superradiant} shows the effective rate of decay from $N_{r0}$ to $N_{r0}/e$ as a function of $N_{r0}$, starting from $N_z = -\Gamma_{N,2} / a$. Given that this rate is dynamic, this e-fold style calculation provides a proxy for useful integration time. We find that, for the simulation parameters defined in Table \ref{tab:wide_parameters}, this effective rate scales like $N_r^{1.9}$ above its baseline. 

While the radiation damping term $a(\vec{N})$ is constant in the limit of small $\lambda$, it will pick up a dependence on $N_z$ to first order and $N_r$ at higher orders. For a $^{87}\text{Rb}-^{129}\text{Xe}$ system the full dependence is:

\begin{equation}
    \begin{aligned} \label{a_radiation_damping}
        a = & \frac{\lambda_S \lambda_N S_0 \Gamma_{S,1}}{\Gamma_{S,2}^2 + \lambda_N^2 N_r^2 + (\omega_S+\lambda_N N_z)^2} \\
        & \approx  \frac{\lambda_S \lambda_N S_0 \Gamma_{S,1}}{\Gamma_{S,2}^2 + \omega_S^2}\left( 1-\frac{2\omega_S}{\Gamma_{S,2}^2 + \omega_S^2 } \lambda_N N_z\right) + \mathcal{O}(\lambda^4)
    \end{aligned}
\end{equation}

This creates an asymmetry in the speed of radiation damping, which depends on the alignment between $\vec{N}$ and $\vec{B}_0$. When $N_z$ is the same sign as $\lambda_N \omega_S$, the speed is slower than normal, and vice versa when they are different signs.

As a test, we compare our adiabatic predictions to a spontaneous spin flip observed in a $\text{K-}^3\text{He}$ system by Kornack, Romalis in 2002 \cite{Kornack2002}. This transient involves large transverse excitations, outside the regime in which the original analysis was valid and previously could only be treated by solving coupled equations. The adiabatic formalism, by contrast, treats these large transverse excitations directly and requiring only that the potassium finds equilibrium much faster than the helium. We reproduce the observed envelope from their data, including the previously discussed asymmetric rise and fall, by matching the spin flip motion to Equations \ref{simple_motion} and \ref{simple_aomega}. Notice how the fast buildup of magnetization followed by a slower roll-off indicates that, in the Kornack Romalis system, their pumping direction was anti-aligned with their magnetic field.

The ability of our model to reproduce radiation damping demonstrates its ability to describe highly non-linear transients with a single self-coupling. This description succeeds even when transverse excitations are large, which was previously a limiting factor, and can be easily extended to the strongly-coupled limit. Moreover, this sets the stage for other systematics in the subsections that follow, most of which involve the radiation-damping interaction term.

\subsubsection{Is there an inherently oscillatory configuration?} \label{section-nuclear-maser}

Given that spontaneous spin flips generate a brief impulse of transverse magnetization, a natural question is whether or not this introduces a new oscillatory state that maintains a net transverse magnetization. Of course, we already know that self-sustaining oscillations can occur due to external driving, such as the application of a resonant transverse field as feedback \cite{Chupp1994zeemanmasers}, or bell-bloom harmonic transverse pumping \cite{BellBloom1961transversepumping}, but could the application of pumping alone be sufficient? Unsurprisingly, this section will conclude that there is no such state at least under spin-temperature conditions.

If it were to exist, the terms $a(\vec{N}), R_z(\vec{N})$ must be primarily responsible, as they could act to rotate the optically pumped magnetization from the $\hat{z}$ direction into the transverse plane. However, working purely through the pumping ($S_0$) terms, the signs of these terms seem to be restricted such that they may never form an equilibrium.

Though, notice that flipping the pump polarization (i.e. the sign of $S_0$) flips the sign of both the pump-like ($r$) effect and the field-like ($\lambda^2$) damping effect, while the mixed ($\lambda r$) damping effect does not flip. Rather, this effect flips with the field orientation $\omega_S$. Should the pumping direction be anti-aligned with the field, it is possible to obtain an $a(\vec{N})$ with the opposite sign to $R_z(\vec{N})$, introducing the possibility of a self-maintained maser state. The requirement for such a maser would be:

\begin{equation} \label{maser_condition}
\left( \Gamma_N + \delta\Gamma_{N,1}\right) \left( \Gamma_N + \delta\Gamma_{N,2} \right) + (a - \delta a) R_z \leq 0.
\end{equation}

We can show that this inequality can never be satisfied in the adiabatic regime, i.e. the existence of a simple maser is impossible with only spin exchange and optical pumping within a spin-temperature distribution. Writing out the full dependence of each term, we get: \footnote{evaluated at $N_r = 0$, $N_z = R_z/\Gamma_N$, with $\Gamma_N' \equiv \Gamma_{N,1} - r_Sr_N/\Gamma_S$. Multiplying by $\Gamma_{\text{Char}}^2 > 0$ clears every denominator. The resulting expression is accurate to all orders in $\lambda$. On the second line, we minimized over $S_0$ by choosing $S_0^* = -(\Gamma_N - r_S)\,\omega_S / (2 \Gamma_S \lambda_S)$, and using $\lambda_S/\lambda_N = r_S/r_N$ which guarantees the $S_0^2$ coefficient is positive so that this minimum exists. In the third line, we used $r_N \leq \Gamma_S$ and $r_S \leq \Gamma_N$.}

\begin{equation} \label{maser_bound}
\begin{aligned}
& \frac{\Gamma_{\text{Char}}^2}{\Gamma_N} \left[ \Gamma_N \left( \Gamma_N + \delta\Gamma_{N,2} \right) + a R_z \right] \\
&\; = \Gamma_S^2 \Gamma_N' + \Gamma_N \omega_S^2 \\
&\quad + \frac{r_S}{\Gamma_N'} \Big[ (\Gamma_N - r_S) \lambda_N \omega_S S_0 + \Gamma_S \lambda_S \lambda_N S_0^2 \Big] \\
&\; \geq \Gamma_S^2 \Gamma_N' + \Gamma_N \omega_S^2 - \frac{r_N (\Gamma_N - r_S)^2}{4 \Gamma_S \Gamma_N'}\, \omega_S^2 \\
&\; \geq \Gamma_S^2 \Gamma_N' + \tfrac{3}{4} \Gamma_N \omega_S^2 \; > \; 0
\end{aligned}
\end{equation}
with $\Gamma_{\text{Char}}$ defined in Equation \ref{rbxe_parameters}. This is in conflict with the maser requirement given in Equation \ref{maser_condition}, showing that these conditions do not allow for a self-sustaining oscillation. Given that lifting the assumptions such as $\Gamma_{S,N,1} = \Gamma_{S,N,2}$ or non-uniform pumping can only rescale these terms or add small corrections (e.g.\ $\delta a / a \sim 10^{-3}$ for typical parameters, Appendix~\ref{app-t1t2}), we expect this result to hold in more general cases as well.

The core relationship that creates this limitation is $\lambda_S/\lambda_N = r_S/r_N$. This is a hard relationship to break, given that changing the magnitude of these ratios would involve breaking the $[\text{Xe}], [\text{Rb}]$ scaling of the spin-exchange interaction. However, if the value was sign-flipped, but the magnitude remained constant i.e $\lambda_S/\lambda_N = -r_S/r_N$, a self-sustaining oscillation would become possible. 

There are some viable avenues remaining for achieving this relationship, in particular if the rubidium F-manifolds are driven out of their spin-temperature distributions. For example if lasers emptied the $F=2$ manifold then the net electron spin will point opposite to $\langle\vec{F}\rangle$ \cite{happer2010textbook}, flipping the sign of $\omega_S, \lambda_N$ but leaving $\lambda_S, r_S, r_N$ unchanged.  Whether such a configuration can be devised that does not excessively disturb the rubidium dynamics is an open question.

\subsection{The Dark Equation of Motion} \label{section-dark-motion}

Nuclear magnetometers with alkali read-out use dark time measurements to reduce the impacts of rubidium on their system. During dark-time, optical pumping is turned off, (i.e $S_0 = 0$), which kills the primary source of rubidium magnetization and likewise the system's ability to measure nuclear precession.  The precession frequency can measured by tracking the phase entering and exiting dark time period, or by a Ramsey technique \cite{limes2018comagnetometry}.  However, magnetized noble gas spins still back-polarize the rubidium, allowing for the slow species to acquire adiabatic interaction terms despite the lack of optical pumping.

During this dark time, the fast-species equilibrium position can be computed as follows:
\begin{equation}
\begin{aligned}
        & \vec{S} = \frac{r_N}{\Gamma_S \left[ \lambda_N^2 N_r^2 + (\omega_S + \lambda_N N_z)^2 + \Gamma_S^2 \right]} \cdot
    \\ & \left[ \left( (\omega_S + \lambda_N N_z)(\omega_S N_z + \lambda_N N^2) + N_z \Gamma_S^2 \right) \hat{z} \right.
    \\ & + \left( \lambda_N (\omega_S N_z + \lambda_N N^2) + \Gamma_S^2 \right) \vec{N}_r
    \\ & \left. + \Gamma_S \omega_S (\hat{z} \times \vec{N}_r) \right]
\end{aligned}
\end{equation}

This leads to the following self-interaction terms for the slow species:

\begin{equation} \label{dark_parameters}
\begin{aligned}
 a \approx &-\frac{\lambda_S\, \omega_S\, r_N}{\Gamma_S^2 + \omega_S^2}
\\  \delta \omega \approx &\frac{\lambda_S\, r_N\, \omega_S}{\Gamma_S (\Gamma_S^2 + \omega_S^2)} \left[ \omega_S N_z + \lambda_N \left( N_r^2 + \frac{\Gamma_S^2 - \omega_S^2}{\Gamma_S^2 + \omega_S^2} N_z^2 \right) \right] \\
& + \frac{r_S r_N\, \omega_S}{\Gamma_S^2 + \omega_S^2}
\\  R_z \approx &\frac{r_N r_S}{\Gamma_S} N_z
\\ \delta\Gamma_{N,2} \approx &-\frac{r_S r_N\, \Gamma_S}{\Gamma_S^2 + \omega_S^2}
\end{aligned}
\end{equation}

where $S_0 = \Gamma_P = 0$ in all these equations, meaning that $\Gamma_S = 3.6$ kHz in this system rather than the value given in Table \ref{tab:wide_parameters}. 

This frequency shift is impressively persistent, surviving even in the limit of $N \rightarrow 0$ with a $r_S r_N$ scaling. This is due to the component of $\vec{S}_{\text{eq}}$ leading the oscillation $\vec{N}_r$ exerting an additional torque via spin-exchange pumping that depends linearly on $N_r$ i.e a constant frequency shift. This evaluates to $\sim 5.6 \,\mu \text{rad/s}$ for our simulation parameters, which should be easily measurable, although typically small compared to the $N_z$, $N_r^2$ terms. 

\begin{figure*}[!t]
    \centering
    \includegraphics[width=\textwidth]{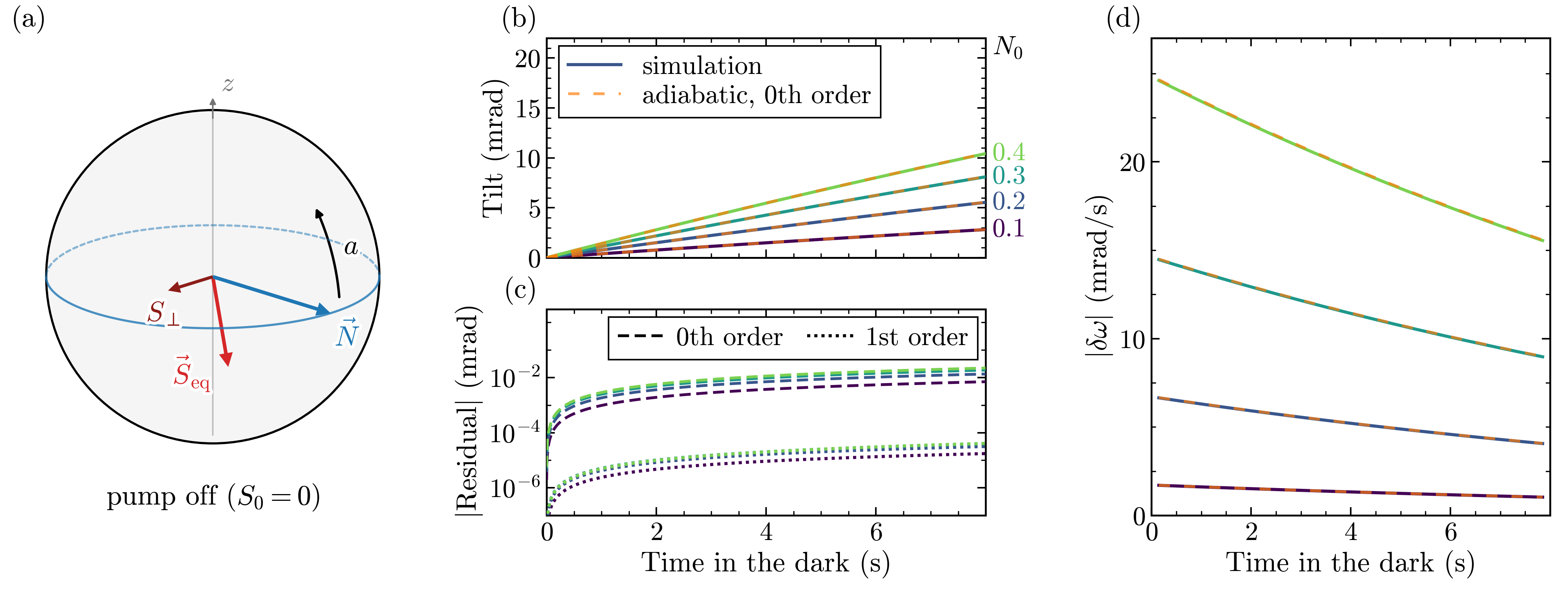}
    \caption{Motion of the slow-species (xenon) while the cell is optically dark. \textbf{a)} Rubidium is still back-pumped by xenon through the much weaker $r_N$ term, and radiation damping persists as a result. \textbf{b)} In this simulation of the $^{87}$Rb--$^{129}$Xe system, we see about $10\, \text{mrad}$ of rotation into the z axis over 8 seconds for large transverse magnetizations ($N_0 =N_{r,0} = 0.4$). and roughly $3 \, \text{mrad}$ at low magnetizations ($N_0 = 0.1$). \textbf{c)} We compare the full simulated drift to the adiabatic approximation at both leading and first order and see that this is well predicted to $10^{-3}$ fractional precision at leading order and $10^{-6}$ at first order. \textbf{d)} these tilts result in drifting frequency shifts that scale like $N_0^2$.}
    \label{fig:main_figure}
\end{figure*}

The $N_r^2$ and $N_z^2$ terms imply that this frequency shift will have rough $e^{-2\Gamma_2 t}$ and $e^{-2\Gamma_1 t}$ shapes over large time scales, and that drifts will be present during precession regardless of the target tip angle. The drift in $\delta \omega$ after a tip into the transverse plane can be described to $\mathcal{O}(t^2)$ as follows:

\begin{equation}
\begin{aligned}
    \delta \omega(t) \approx & \frac{\lambda_S \lambda_N r_N\, \omega_S}{\Gamma_S (\Gamma_S^2 + \omega_S^2)} N_0^2 + \frac{r_S r_N\, \omega_S}{\Gamma_S^2 + \omega_S^2}
    \\ & - \frac{\lambda_S r_N\, \omega_S}{\Gamma_S (\Gamma_S^2 + \omega_S^2)} \left( 2\Gamma_{N,2} \lambda_N + \frac{\lambda_S r_N\, \omega_S^2}{\Gamma_S^2 + \omega_S^2} \right) N_0^2\, t,
\end{aligned}
\end{equation}


where $N_0$ is the net magnetization magnitude at the start of the measurement. 

The $N_0^2$ scaling is notable, implying that this issue becomes much more dramatic at higher noble gas magnetizations. Moreover, this is a drift that cannot be cancelled out by co-magnetometry. For the parameters detailed in Table \ref{tab:wide_parameters}, and $N_0 = 0.1$, this evaluates to a significant frequency drift:

\begin{equation}
    \delta\omega(t) \approx 1.70\times10^{-3}\,\text{rad/s} \;-\; 1.10\times10^{-4}\,\text{rad/s}^2 \cdot t.
\end{equation}

For comparison modern precision physics experiments push $\leq \text{100 nHz}$ frequency measurements over hundreds of seconds \cite{Sachdeva2019,Gemmel2010b,Terrano_2021,Graner2016,Thrasher2019,Limes2019a,zhang2026,Brown2010,Peck2012}.

A way to avoid this category of drifts like is to actively depolarize the rubidium during the dark time. If done properly, this can effectively zero the rubidium polarization seen by the xenon and eliminate the drift. However, care must be taken to ensure that the transverse components of rubidium are also being zeroed, or else the measurement will still be limited by the $\sim 5.6\, \mu \text{rad} / \text{sec}$ torque shift from $\vec{S}_{\perp}$.

We have outlined the main source of rubidium-induced drifts during a dark time measurement of xenon frequency, and how it scales with experimental parameters. This quantitative analysis highlights a $N_0^2$ lever to assess and optimize performance, as well as quantitative requirements on experimental parameters when trying to minimize frequency drift.

\subsection{Effective Xe-He Interactions Mediated by Rubidium} \label{section-xehe-interaction}
Nuclear co-magnetometers utilize two nuclear species with different gyromagnetic ratios (e.g $^{129} \text{Xe}$ and $^{3}\text{He}$) to minimize sensitivity to magnetic field drifts and isolate non-magnetic and BSM physics from magnetic effects \cite{limes2018comagnetometry,Sachdeva2019,Thrasher2019,Terrano_2021,Bulatowicz2013}. However, interactions between nuclear species, such as spin exchange collisions, cause the co-magnetometer frequency to drift and thus affecting the measurement quality \cite{Terrano2019b, Limes2019a}. This section outlines an additional xenon-helium effective interaction, mediated by rubidium, which is weaker during dark time but appears nonetheless. 

In order to explain this effect, we need to extend our adiabatic model to one fast species (rubidium) and two slow species (xenon and helium)\footnote{This can also be done with $^{129}\text{Xe}$ $^{131}\text{Xe}$ co-magnetometers. The choice of xenon and helium is personal favoritism.}. Each slow species $i$ will carry its own field-like couplings: $\lambda_{Si}$ characterizing its back-action on the fast species, and $\lambda_{iS}$ characterizing the action of the fast species onto it. The fast-species equation of motion generalizes by the replacement $\omega_S \hat{z} + \lambda_N \vec{N} \rightarrow \omega_z^{\text{tot}} \hat{z} + \vec{\lambda}_r^{\text{tot}}$, where

\begin{equation}
\begin{aligned}
    \omega_z^{\text{tot}} &= \omega_S + \lambda_{SN} N_z + \lambda_{SM} M_z \\
    \vec{\lambda}_r^{\text{tot}} &= \lambda_{SN} \vec{N}_r + \lambda_{SM} \vec{M}_r
\end{aligned}
\end{equation}

In other words, both species tilt and saturate the rubidium through a total interaction vector. The fast-species equilibrium retains its single-species functional form under this replacement:

\begin{equation} \label{S_eq_two_species}
\begin{aligned}
    \vec{S}^{(\text{eq})} = &
    \frac{S_0\, \Gamma_S}{\Gamma_S^2 + (\lambda_r^{\text{tot}})^2 + (\omega_z^{\text{tot}})^2} \cdot \\
    & \left[ \frac{(\omega_z^{\text{tot}})^2 + \Gamma_S^2}{\Gamma_S}\, \hat{z}
    + \frac{\omega_z^{\text{tot}}}{\Gamma_S}\, \vec{\lambda}_r^{\text{tot}} \right. \\
    & \left. \; - \left( \hat{z} \times \vec{\lambda}_r^{\text{tot}} \right) \right]
\end{aligned}
\end{equation}

This is effectively the same, but now $\Gamma_S$ (the fast-species response denominator) operates relative to the total transverse field vector $\vec{\lambda}_r^{\text{tot}}$ instead of just $\lambda_{SN} \vec{N}$. This results in the following new components for the slow-species equations of motion:

\begin{equation} \label{cross_eom}
\begin{aligned}
\frac{d}{dt} N_z \supset &\;
a_{NM}  \left( \cos{\Delta \phi}
-\frac{\omega_z^{\text{tot}}}{\Gamma_S} \sin{\Delta \phi} \right) N_r M_r\\
\frac{d}{dt} N_r \supset &
-a_{NM} \left( \cos{\Delta \phi}
-\frac{\omega_z^{\text{tot}}}{\Gamma_S} \sin{\Delta \phi} \right) N_z M_r  \\
\frac{d}{dt} \phi_N \supset &
-a_{NM}\left( \sin{\Delta \phi} + \frac{\omega_z^{\text{tot}}}{\Gamma_S}\cos{\Delta \phi}\right) \frac{N_z M_r}{N_r}
\end{aligned}
\end{equation}

\begin{equation} \label{cross_couplings}
    a_{NM} = \frac{ \lambda_{NS}\, \lambda_{SM}\, S_0\, \Gamma_S}{\Gamma_S^2 + (\lambda_r^{\text{tot}})^2 + (\omega_z^{\text{tot}})^2},
\end{equation}
where $\Delta \phi$ is the angle between the transverse projections of the two slow species. 

If $\vec{N}$ and $\vec{M}$ have different precession frequencies, these couplings will be constantly oscillating, creating small bounces in the components $N_z$, $N_r$, and $\phi$. For the case of xenon and helium, their precession rates differ greatly, by a factor of $\sim 2.75$. In most operating regimes like this, we can reasonably declare $|\Delta \omega| \gg a_{NM}$, and that therefore these terms in Eq.~\ref{cross_eom} will average to zero, with Bloch--Siegert style corrections at order $a_{MN}a_{NM} / |\Delta \omega|$ \cite{BlochSiegert1940frequencyshift}. In this case, the only remaining interaction between the two slow species is through their shifts to the fast-species denominator, which characterizes how the species saturate the fast species and thereby adjust the strengths of the already-existing self-interaction terms at third order in interaction strength.

\begin{equation} \label{secular_cross_parameters}
\begin{aligned}
& \delta \omega_N \approx \lambda_{NS} S_0
\Bigg( 1 - \frac{\lambda_{SN}\, \omega_S N_z + (\lambda_{SN} N_r)^2 + (\lambda_{SM} M_r)^2}{\Gamma_S^2 + \omega_S^2}
\\
& \qquad\qquad\quad - \frac{(\Gamma_S^2 - \omega_S^2)\, \lambda_{SN} N_z \left( \lambda_{SN} N_z + \lambda_{SM} M_z \right)}{(\Gamma_S^2 + \omega_S^2)^2} \Bigg)
\\
& R_{z,N} \approx r_{NS} S_0
\left( 1 - \frac{(\lambda_{SN} N_r)^2 + (\lambda_{SM} M_r)^2}{\Gamma_S^2 + \omega_S^2} \right)
\\
& a_N \rightarrow a_N
\left( 1 - \frac{2 \omega_S \left( \lambda_{SN} N_z + \lambda_{SM} M_z \right)}{\Gamma_S^2 + \omega_S^2} \right)
\end{aligned}
\end{equation}

with symmetric expressions for the helium ($M$) species and analogous corrections to $a$ and $\delta\Gamma_N$, plus further-suppressed pumping terms proportional to $r_{NS}$. Evaluating at  $M_r = 0.1$, $\kappa_{\text{HeRb}} = 5.6$ \cite{Romalis1998xehespinexchange}\footnote{evaluated at $385 \, K$}, $r_{\text{SM}} = 1.8 \, \text{Hz}$ \cite{Chann2002rbhespinexchange}, $\Gamma_{1,\text{He}} = 2 \, \text{mHz}$, and $[\text{He}] = 1 \, \text{Amagat}$, this evaluates to a secular frequency shift of $\delta \omega_N\sim 9 \, \text{mHz}$.

The Bloch-Siegert corrections to this secular approximation can be approximated to leading order in the couplings as

\begin{equation} \label{bloch_siegert}
\begin{aligned}
    \delta\omega_N^{(2)} \approx\; & \frac{a_{NM}}{\omega_N - \omega_M} \bigg[ a_{MN}\, \frac{\omega_S^2 - \Gamma_S^2}{\Gamma_S^2}\, N_z M_z \\
    & \qquad\quad + \frac{a_{NM}}{2}\, \frac{\omega_S^2 + \Gamma_S^2}{\Gamma_S^2}\, M_r^2 \bigg]
\end{aligned}
\end{equation}
and similarly for $\delta \omega_M^{(2)}$ by exchanging $N \leftrightarrow M$. For xenon and helium both oscillating in the transverse plane with $M_r = 0.1, N_r =0.1$, this would amount to a $-120 \, \mu\text{Hz}$ shift to xenon and $+40\, \text{nHz}$ for helium. The xenon shift is much larger due to the fact that $a_{NM} \sim 55 \, a_{MN}$ for our cell, and is roughly $1 \%$ of the frequency shift without Bloch-Siegert corrections ($9 \, \text{mHz}$). As the total magnetic field becomes larger, the overall fractional shift goes down as expected.

All of these frequency shifts discussed persist in the dark due to back-pumping. We estimate the dark-time shift in the limit of $N_z=M_z=0$ as follows:
\begin{equation}
\delta\omega_N^{\text{dark}} \supset \frac{\lambda_{NS}\, r_{SM}\, \lambda_{SM}\, \omega_S}{\Gamma_S (\Gamma_S^2 + \omega_S^2)} M_r^2
\end{equation}
This is in addition to the single-species dark time drifts we have discussed previously. For $M_r = 0.1$ and $[\text{He}] = 1 \, \text{Amagat}$, this frequency shift evaluates to $\sim 4 \, \mu \text{Hz}$. Likewise to the previous section, this is also an effect that can be canceled out, at least in part, by rapidly flipping the rubidium.

We see that the inclusion of a second species alters motion and frequency dynamics in a way that must be accounted for precision systems. While the direct cross-terms cancel out in the secular limit, they still affect the saturation of rubidium like $[\text{Xe}]^2, [\text{He}]^2$ in a way that cannot be cancelled out by co-magnetometry. 

\section{Discussion and Conclusion}

Starting with a coupled set of two spin-1/2 ensembles, we halved the number of effective degrees of freedom by integrating out the faster modes. For the $^{87}\text{Rb}-^{129}\text{Xe}$ system, this process achieves a description that isolates the spin ensemble of interest, replacing $\vec{S}$ with a set of 6 tractable self-interactions. The core quality that this process relies on is timescale separation, i.e that one part of the system relaxes on timescales much faster than the rest. 

As demonstrated in Figure \ref{fig:adiabatic_accuracy}, randomized simulations show $\sim 99 \%$ accuracy when timescales are separated by a factor of 40. For most $^{87}\text{Rb}-^{129}\text{Xe}$ systems, we would expect this factor to be around $500$.

Adiabatic elimination can be applied even without the simplifying assumptions made in the main body: spin-temperature distributions, uniform pumping, and $T_1 = T_2$. In the appendix, we derive the self-interaction terms for $T_1 \neq T_2$ systems and show how to account for impulses away from adiabatic equilibrium. The core-results all hold, albeit with more complicated expressions. 

When applied to the $^{87}\text{Rb}-{}^{129}\mathrm{Xe}-{}^3\text{He}$ nuclear co-magnetometers, the adiabatic approach empowers a new, accurate description of various interesting phenomena. We characterize ``Alkali-Induced Radiation Damping'' as an asymmetric, super-radiant effect that appears in nuclear systems and induces spontaneous spin flips. Dark-time frequency drifts are characterized to scale with $|N|^2$, getting as large as $270\, \mu \text{Hz}$ for $|N| = 0.1$ but removable by depolarizing rubidium. This dark-time frequency drift is particularly notable in that it is present even as the magnetization goes to zero due to a constant offset term $\propto r_N r_S \omega_S$. We also identify an effective spin interaction between nuclear species, mediated by rubidium and causing secular frequency shifts at $\sim 4\, \mu \text{Hz}$ in the dark and up to $\sim 9 \, \text{mHz}$ while pumped.

We also analyze the requirements for a self-sustaining Nuclear oscillation, induced by balancing the new effective interactions of the adiabatic regime. We identify that such a goal is unattainable for spin-temperature rubidium manifolds, and suggest a possible  scheme that could induce these oscillations by pumping the rubidium into the $F=1$ manifold.

The formulas derived here provide both a comprehensive 
catalog of effective interactions and quantitatively 
accurate physical models for coupled spin ensembles.  
As multi-species quantum systems continue to 
proliferate, intuitive structures such as the one developed here help conceptualize and clarify their subtle and sometimes unexpected behaviors.

\onecolumngrid
\appendix
\section{$\Gamma_1 \neq \Gamma_2$ Full Adiabatic Equation} \label{app-t1t2}
Throughout the main body of the paper, we have assumed that the longitudinal and transverse decay rates of both species have been equal to each other (i.e $\Gamma_S \equiv \Gamma_{S,1}=\Gamma_{S,2}$, $\Gamma_N \equiv \Gamma_{N,1}=\Gamma_{N,2}$). While this produces the simplest set of results, it is in contrast to most physical systems which are subject to all sorts of decoherence. For rubidium vapor outside the SERF regime, Rb-Rb spin-exchange interactions broaden $\Gamma_{S,2}$ but leave $\Gamma_{S,1}$ alone \cite{Happer1977spinexchangedecay, Happer1973rbrbT2}. For xenon gas, the most common source of transverse decoherence is magnetic field gradients \cite{cates1988fieldgradientrelaxation}. In this appendix, we lift the $T_1 = T_2$ approximation for both species and produce the complete result for decay along a local field and pumping along the light axis $\hat{z}$ which is parallel to $\vec{B}_0$. The result is a set of shifts to the effective equation for $\vec{N}$ when compared to the uniform-decay limit, and are proportional to $(\Gamma_{N/S,2}-\Gamma_{N/S,1})$.
    
We write out the full equation of motion for both $\vec{S}$ and $\vec{N}$ with distinct transverse and longitudinal decay rates in Equation \ref{app_t1t2_eom} below. It is important to note that the unitary field-like interaction between $\vec{S}$ and $\vec{N}$ will change the net field experienced by the other species, and thus the definition of longitudinal vs. transverse. The terms which are due to optical pumping i.e $\Gamma_P \hat{z}$ do not get this shift since it is due to external light, not the spin quantization axis.

\begin{equation} \label{app_t1t2_eom}
\begin{aligned}
\frac{d}{dt}\vec{S} &= \vec{\Omega} \times \vec{S} - \left[ \Gamma_{S,2}\mathbb{I} + (\Gamma_{S,1} - \Gamma_{S,2})\, \hat{\Omega}\hat{\Omega}^{T} \right] \vec{S} + \Gamma_P \hat{z} + r_N \vec{N}, \qquad \vec{\Omega} = \omega_S \hat{z} + \lambda_N \vec{N} \\
\frac{d}{dt}\vec{N} &= \vec{B} \times \vec{N} - \left[ \Gamma_{N,2}\mathbb{I} + (\Gamma_{N,1} - \Gamma_{N,2})\, \hat{B}\hat{B}^{T} \right] \vec{N} + r_S \vec{S}, \qquad \vec{B} = \omega_N \hat{z} + \lambda_S \vec{S}
\end{aligned}
\end{equation}

We follow the same process as the main paper, setting $(d/dt) \, \vec{S} =0$ and then solving for $\vec{S}$:

\begin{equation} \label{app_t1t2_Seq}
    \vec{S}^{(\text{eq})} = \frac{\hat{\Omega}\cdot\vec{P}}{\Gamma_{S,1}}\,\hat{\Omega} + \frac{\Gamma_{S,2}\left(\vec{P} - (\hat{\Omega}\cdot\vec{P})\,\hat{\Omega}\right) + \vec{\Omega}\times\vec{P}}{\Gamma_{S,2}^2 + |\vec{\Omega}|^2}, \qquad \vec{P} \equiv \Gamma_P\hat{z} + r_N\vec{N} \\[4pt]
\end{equation}

The first term here contains the entire contribution from $\Gamma_{S,1}$, and is the part of $\vec{S}^{(eq)}$ which is parallel to the net effective field $\hat{\Omega}$ and relaxes longitudinally. Likewise, the second term deals with the part of $\vec{P}$ that is perpendicular to $\vec{\Omega}$, contains no dependence on $\Gamma_{S,1}$, and is zero when $\vec{\Omega}$ is parallel to $\vec{P}$. 

We may split this up into our familiar components in a basis that rotates with $\vec{N}_r$:

\begin{equation} \label{app_t1t2_Seq_components}
\begin{aligned}
    S_\perp^{(\text{eq})} &= -N_r\, \frac{\Gamma_{S,1}\lambda_N S_0 - \omega_S r_N}{\Gamma_{S,2}^2 + \lambda_N^2 N_r^2 + (\omega_S + \lambda_N N_z)^2} \\[4pt]
    S_{||}^{(\text{eq})} &= \frac{\lambda_N N_r \left[ \lambda_N r_N N_r^2 + (\omega_S + \lambda_N N_z)(\Gamma_{S,1} S_0 + r_N N_z) \right]}{\Gamma_{S,1}\left[\lambda_N^2 N_r^2 + (\omega_S + \lambda_N N_z)^2\right]} \\
    &\quad - \frac{\Gamma_{S,2} N_r \left(\Gamma_{S,1}\lambda_N S_0 - \omega_S r_N\right)(\omega_S + \lambda_N N_z)}{\left[\lambda_N^2 N_r^2 + (\omega_S + \lambda_N N_z)^2\right]\left[\Gamma_{S,2}^2 + \lambda_N^2 N_r^2 + (\omega_S + \lambda_N N_z)^2\right]} \\[4pt]
    S_z^{(\text{eq})} &= \frac{(\omega_S + \lambda_N N_z) \left[ \lambda_N r_N N_r^2 + (\omega_S + \lambda_N N_z)(\Gamma_{S,1} S_0 + r_N N_z) \right]}{\Gamma_{S,1}\left[\lambda_N^2 N_r^2 + (\omega_S + \lambda_N N_z)^2\right]} \\
    &\quad + \frac{\Gamma_{S,2}\, \lambda_N N_r^2 \left(\Gamma_{S,1}\lambda_N S_0 - \omega_S r_N\right)}{\left[\lambda_N^2 N_r^2 + (\omega_S + \lambda_N N_z)^2\right]\left[\Gamma_{S,2}^2 + \lambda_N^2 N_r^2 + (\omega_S + \lambda_N N_z)^2\right]}
\end{aligned}
\end{equation}

where $S_0 \equiv \Gamma_P / \Gamma_{S,1}$. We turn these into slow-species effective parameters via the established procedure:

\begin{equation} \label{app_t1t2_rb_parameters}
\begin{aligned}
a &= \frac{\lambda_S \left( \Gamma_{S,1}\lambda_N S_0 - \omega_S r_N \right)}{\Gamma_{S,2}^2 + \lambda_N^2 N_r^2 + (\omega_S + \lambda_N N_z)^2} \\[6pt]
\delta\omega &= \frac{\lambda_S\, \omega_S \left[ \lambda_N r_N N_r^2 + (\omega_S + \lambda_N N_z)(\Gamma_{S,1} S_0 + r_N N_z) \right]}{\Gamma_{S,1}\left[ \lambda_N^2 N_r^2 + (\omega_S + \lambda_N N_z)^2 \right]}
 - \frac{r_S \left( \Gamma_{S,1}\lambda_N S_0 - \omega_S r_N \right)}{\Gamma_{S,2}^2 + \lambda_N^2 N_r^2 + (\omega_S + \lambda_N N_z)^2} \\
&\quad + \frac{\lambda_S \Gamma_{S,2} \left( \Gamma_{S,1}\lambda_N S_0 - \omega_S r_N \right) \left[ \lambda_N (N_r^2 + N_z^2) + \omega_S N_z \right]}{\left[ \lambda_N^2 N_r^2 + (\omega_S + \lambda_N N_z)^2 \right]\left[ \Gamma_{S,2}^2 + \lambda_N^2 N_r^2 + (\omega_S + \lambda_N N_z)^2 \right]} \\[6pt]
R_z &= \frac{r_S (\omega_S + \lambda_N N_z)\left[ \lambda_N r_N N_r^2 + (\omega_S + \lambda_N N_z)(\Gamma_{S,1} S_0 + r_N N_z) \right]}{\Gamma_{S,1}\left[ \lambda_N^2 N_r^2 + (\omega_S + \lambda_N N_z)^2 \right]} \\
&\quad + \frac{r_S \Gamma_{S,2}\, \lambda_N N_r^2 \left( \Gamma_{S,1}\lambda_N S_0 - \omega_S r_N \right)}{\left[ \lambda_N^2 N_r^2 + (\omega_S + \lambda_N N_z)^2 \right]\left[ \Gamma_{S,2}^2 + \lambda_N^2 N_r^2 + (\omega_S + \lambda_N N_z)^2 \right]} \\[6pt]
\delta\Gamma_{N,2} &= -\frac{r_S \lambda_N \left[ \lambda_N r_N N_r^2 + (\omega_S + \lambda_N N_z)(\Gamma_{S,1} S_0 + r_N N_z) \right]}{\Gamma_{S,1}\left[ \lambda_N^2 N_r^2 + (\omega_S + \lambda_N N_z)^2 \right]} \\
&\quad + \frac{r_S \Gamma_{S,2} (\omega_S + \lambda_N N_z) \left( \Gamma_{S,1}\lambda_N S_0 - \omega_S r_N \right)}{\left[ \lambda_N^2 N_r^2 + (\omega_S + \lambda_N N_z)^2 \right]\left[ \Gamma_{S,2}^2 + \lambda_N^2 N_r^2 + (\omega_S + \lambda_N N_z)^2 \right]}
\end{aligned}
\end{equation}

Notice how lifting the fast-species split alone does not generate the remaining two parameters of Equation~\ref{xe_new_eom_intro}, $\delta a$ and $\delta\Gamma_{N,1}$. The slow-species equation of motion keeps its form, which makes sense given that these four terms describe all effects that could occur from spin-exchange interactions alone. The radiation damping term $a$ hardly changes, with the only notable differences being that $\Gamma_S \rightarrow \Gamma_{S,2}$ in the denominator and that $\Gamma_{S} \rightarrow \Gamma_{S,1}$ in the numerator. Additionally, we may sanity check our work by taking $\Gamma_{S,1} \rightarrow \Gamma_{S,2} \equiv \Gamma_{S}$, from which we recover the original shift expressions in Equation \ref{rbxe_parameters}. In order to get new terms in our slow-species (Xe) equation of motion, we must lift the slow-species (Xe) longitudinal-transverse split. Re-writing its corresponding equation of motion in terms of more familiar components, we get the following equation:

\begin{equation} \label{app_t1t2_xe_projection}
\begin{aligned}
    \frac{d}{dt} N_z &= -B_\perp N_r + r_S S_z^{(\text{eq})} - \Gamma_{N,1} N_z + (\Gamma_{N,1} - \Gamma_{N,2}) \frac{B_{||}^2 + B_\perp^2}{B^2} N_z - (\Gamma_{N,1} - \Gamma_{N,2}) \frac{B_z B_{||}}{B^2} N_r \\
    \frac{d}{dt} N_r &= B_\perp N_z + r_S S_{||}^{(\text{eq})} - \Gamma_{N,2} N_r - (\Gamma_{N,1} - \Gamma_{N,2}) \frac{B_{||}^2}{B^2} N_r - (\Gamma_{N,1} - \Gamma_{N,2}) \frac{B_z B_{||}}{B^2} N_z \\
    \frac{d}{dt} \phi &= B_z - B_{||} \frac{N_z}{N_r} + r_S \frac{S_\perp^{(\text{eq})}}{N_r} - (\Gamma_{N,1} - \Gamma_{N,2}) \frac{B_\perp \left( B_z N_z + B_{||} N_r \right)}{B^2 N_r} \\
    & \left( B_z = \omega_N + \lambda_S S_z^{(\text{eq})}, \quad B_{||} = \lambda_S S_{||}^{(\text{eq})}, \quad B_\perp = \lambda_S S_\perp^{(\text{eq})}, \quad B^2 = B_z^2 + B_{||}^2 + B_\perp^2 \right)
\end{aligned}
\end{equation}

This manifests most clearly as a frequency shift $\delta \omega$, decay rate corrections to $\Gamma_{N,1}$ and $\Gamma_{N,2}$, and an asymmetric $\delta a$ term. We write the result in terms of $S^{(eq)}$ below (Equation \ref{app_t1t2_xe_parameters}), for the sake of compactness and readability. 

\begin{equation} \label{app_t1t2_xe_parameters}
\begin{aligned}
    \delta a &= (\Gamma_{N,2} - \Gamma_{N,1}) \frac{\lambda_S (\omega_N + \lambda_S S_z^{(\text{eq})})}{(\omega_N + \lambda_S S_z^{(\text{eq})})^2 + \lambda_S^2 \left( (S_{\perp}^{(\text{eq})})^2 + (S_{||}^{(\text{eq})})^2 \right)} \frac{S_{||}^{(\text{eq})}}{N_r} \\
    \delta \Gamma_{N,1} &= (\Gamma_{N,2} - \Gamma_{N,1}) \frac{\lambda_S^2 \left( (S_{\perp}^{(\text{eq})})^2 + (S_{||}^{(\text{eq})})^2 \right)}{(\omega_N + \lambda_S S_z^{(\text{eq})})^2 + \lambda_S^2 \left( (S_{\perp}^{(\text{eq})})^2 + (S_{||}^{(\text{eq})})^2 \right)} \\
    \delta \Gamma_{N,2} &\supset -(\Gamma_{N,2} - \Gamma_{N,1}) \frac{\lambda_S^2 (S_{||}^{(\text{eq})})^2}{(\omega_N + \lambda_S S_z^{(\text{eq})})^2 + \lambda_S^2 \left( (S_{\perp}^{(\text{eq})})^2 + (S_{||}^{(\text{eq})})^2 \right)} \\
    \delta \omega &\supset (\Gamma_{N,2} - \Gamma_{N,1}) \frac{\lambda_S S_{\perp}^{(\text{eq})} \left[ (\omega_N + \lambda_S S_z^{(\text{eq})}) N_z + \lambda_S S_{||}^{(\text{eq})} N_r \right]}{\left[ (\omega_N + \lambda_S S_z^{(\text{eq})})^2 + \lambda_S^2 \left( (S_{\perp}^{(\text{eq})})^2 + (S_{||}^{(\text{eq})})^2 \right) \right] N_r}
\end{aligned}
\end{equation}

 Note how, in the limit of the net effective field becoming entirely transverse due to $\lambda_S \vec{S}$ becoming the dominant contribution, $\Gamma_{N,1}+\delta \Gamma_{N,1} \rightarrow \Gamma_{N,2}$. While the symmetric $a$ term is a magnetization-conserving effect, the asymmetric term $\delta a$ actively destroys or builds magnetization (depending on its sign) at a speed that scales with $N_r$.

 We expand to leading non-vanishing order in $\lambda_N$ and $r_N$ and split each term into a 'familiar' part and a $(\Gamma_2 - \Gamma_1)$ type correction which vanishes in the limit of equal transverse and longitudinal decay rates. The slow-species terms appear at first order ($\delta a$) and also at second order ($\delta\Gamma_{N,1}$ and $\delta\Gamma_{N,2}$), given below:

\begin{equation} \label{app_t1t2_expanded_parameters}
\boxed{\begin{aligned}
a &\approx \frac{\lambda_S \left( \Gamma_{S,2} \lambda_N S_0 - \omega_S r_N \right)}{\Gamma_{S,2}^2 + \omega_S^2}
 - (\Gamma_{S,2} - \Gamma_{S,1}) \frac{\lambda_S \lambda_N S_0}{\Gamma_{S,2}^2 + \omega_S^2} \\[6pt]
\delta a &\approx (\Gamma_{N,2} - \Gamma_{N,1}) \frac{\lambda_S \left[ \lambda_N S_0 \left( \Gamma_{S,2}^2 + \omega_S^2 - \Gamma_{S,1}\Gamma_{S,2} \right) + \omega_S \Gamma_{S,2} r_N \right]}{\omega_S \left( \Gamma_{S,2}^2 + \omega_S^2 \right) \left( \omega_N + \lambda_S S_0 \right)} \\[6pt]
\delta\omega &\approx \lambda_S \left( S_0 + \frac{r_N}{\Gamma_{S,1}} N_z \right)
 - \frac{\lambda_S N_z \left( \lambda_N S_0\, \omega_S + \Gamma_{S,2}r_N \right)}{\Gamma_{S,2}^2 + \omega_S^2}
 - \frac{r_S \left( \Gamma_{S,2} \lambda_N S_0 - \omega_S r_N \right)}{\Gamma_{S,2}^2 + \omega_S^2} \\
&\quad + (\Gamma_{S,2} - \Gamma_{S,1}) \frac{\lambda_N S_0}{\Gamma_{S,2}^2 + \omega_S^2} \left( r_S - \frac{\lambda_S \Gamma_{S,2}}{\omega_S} N_z \right) - (\Gamma_{N,2} - \Gamma_{N,1}) \frac{\lambda_S \left( \Gamma_{S,1}\lambda_N S_0 - \omega_S r_N \right) N_z}{\left( \Gamma_{S,2}^2 + \omega_S^2 \right) \left( \omega_N + \lambda_S S_0 \right)} \\[6pt]
R_z &\approx r_S \left( S_0 + \frac{r_N}{\Gamma_{S,1}} N_z \right) \\[6pt]
\delta\Gamma_{N,1} &\approx (\Gamma_{N,2} - \Gamma_{N,1}) \frac{\lambda_S^2 N_r^2 \left\{ \left[ \lambda_N S_0 \left( \Gamma_{S,2}^2 + \omega_S^2 - \Gamma_{S,1}\Gamma_{S,2} \right) + \omega_S \Gamma_{S,2} r_N \right]^2 + \omega_S^2 \left( \Gamma_{S,1}\lambda_N S_0 - \omega_S r_N \right)^2 \right\}}{\omega_S^2 \left( \Gamma_{S,2}^2 + \omega_S^2 \right)^2 \left( \omega_N + \lambda_S S_0 \right)^2} \\[6pt]
\delta\Gamma_{N,2} &\approx -\frac{r_S \left( \Gamma_{S,2}r_N + \lambda_N \omega_S S_0 \right)}{\Gamma_{S,2}^2 + \omega_S^2}
 - (\Gamma_{S,2} - \Gamma_{S,1}) \frac{r_S \lambda_N S_0\, \Gamma_{S,2}}{\omega_S \left( \Gamma_{S,2}^2 + \omega_S^2 \right)} \\
&\quad - (\Gamma_{N,2} - \Gamma_{N,1}) \frac{\lambda_S^2 N_r^2 \left[ \lambda_N S_0 \left( \Gamma_{S,2}^2 + \omega_S^2 - \Gamma_{S,1}\Gamma_{S,2} \right) + \omega_S \Gamma_{S,2} r_N \right]^2}{\omega_S^2 \left( \Gamma_{S,2}^2 + \omega_S^2 \right)^2 \left( \omega_N + \lambda_S S_0 \right)^2}
\end{aligned}}
\end{equation}

A couple features of this result are worth noting. Firstly, radiation damping is weakened. The frequently dominant contribution to this term i.e the $\lambda_N$ part is reduced by $\Gamma_{S,1}/\Gamma_{S,2}$. This is because radiation damping is primarily caused by transverse rubidium, and a larger $\Gamma_{S,2}$ can significantly suppress such components. In systems with ultra-high transverse decoherence such that $\Gamma_{S,2} \gg \Gamma_{S,1}$, we would expect to barely see any radiation damping at all.
 
In addition, the corrections to $\delta\omega$ and $\delta\Gamma_{N,2}$ contain terms that scale like $1/\omega_S$. These terms come from the longitudinal part of $\vec{S}^{(\text{eq})}$, which lies along the local field $\hat{\Omega}$, tilted from $\hat{z}$ by an angle $\approx \lambda_N N_r / \omega_S$. Its important to note that the $\omega_S \rightarrow 0$ divergence is not physical, as our choice of expansion requires $|\lambda_N \vec{N}| \ll |\omega_S|$. The expression in absence of this expansion can be calculated via Equation \ref{app_t1t2_xe_parameters}.
 
Third, the slow-species anisotropy ($\delta a$) is a small correction for typical parameters. Neglecting $r_N$ terms, the ratio of the asymmetric to the symmetric term is
\begin{equation} \label{app_t1t2_da_ratio}
    \frac{\delta a}{a} \approx (\Gamma_{N,2}-\Gamma_{N,1}) \frac{\Gamma_{S,2}^2 + \omega_S^2 - \Gamma_{S,1}\Gamma_{S,2}}{\Gamma_{S,1}\,\omega_S\,(\omega_N + \lambda_S S_0)},
\end{equation}
For the parameters of Table \ref{tab:wide_parameters}, the above expression evaluates to $\approx 0.08\,\text{s} \times (\Gamma_{N,2}-\Gamma_{N,1})$, or about $0.2\%$ for a $20$~mHz split. Though its important to note that this ratio can get large in the limit $\Gamma_{S,2} \gg \Gamma_{S,1}$, because $a$ would become suppressed but $\delta a$ would not. 

As the adiabatic approximation is lifted to first order, like in Section \ref{adiabatic-lifting} but with the transverse longitudinal splitting, the expression becomes slightly more involved but still succinct. Note that there are no corrections to the terms $\delta a$, $\delta \Gamma_{N,1}$, and $R_z$ at this order.

\begin{equation} \label{app_t1t2_nonadiabatic}
\begin{aligned}
    a &\rightarrow a + \frac{\lambda_S \lambda_N S_0}{(\Gamma_{S,2}^2+\omega_S^2)^2} \left[ 2\Gamma_{S,2} \omega_S \omega_N + (\Gamma_{S,2}^2 - \omega_S^2)\Gamma_{N,2} - \frac{\Gamma_{S,2}-\Gamma_{S,1}}{\omega_S} \Big( (\omega_S^2 - \Gamma_{S,2}^2)\,\omega_N + 2\Gamma_{S,2} \omega_S \Gamma_{N,2} \Big) \right] \\[4pt]
    \delta\omega &\rightarrow \delta\omega - \frac{\lambda_S \lambda_N S_0\, N_z}{(\Gamma_{S,2}^2+\omega_S^2)^2} \bigg[ (\omega_S^2 - \Gamma_{S,2}^2)\,\omega_N + 2\Gamma_{S,2} \omega_S \Gamma_{N,2} \\
    &\qquad\qquad\qquad\qquad\qquad\qquad + \frac{\Gamma_{S,2}-\Gamma_{S,1}}{\omega_S} \Big( 2\Gamma_{S,2} \omega_S \omega_N + (\Gamma_{S,2}^2 - \omega_S^2)\Gamma_{N,2} \Big) \bigg] \\
    &\quad - \frac{r_S \lambda_N S_0}{(\Gamma_{S,2}^2+\omega_S^2)^2} \left[ 2\Gamma_{S,2} \omega_S \omega_N + (\Gamma_{S,2}^2 - \omega_S^2)\Gamma_{N,2} - \frac{\Gamma_{S,2}-\Gamma_{S,1}}{\omega_S} \Big( (\omega_S^2 - \Gamma_{S,2}^2)\,\omega_N + 2\Gamma_{S,2} \omega_S \Gamma_{N,2} \Big) \right] \\[4pt]
    \delta\Gamma_{N,2} &\rightarrow \delta\Gamma_{N,2} - \frac{r_S \lambda_N S_0}{(\Gamma_{S,2}^2+\omega_S^2)^2} \bigg[ (\omega_S^2 - \Gamma_{S,2}^2)\,\omega_N + 2\Gamma_{S,2} \omega_S \Gamma_{N,2} \\
    &\qquad\qquad\qquad\qquad\qquad\qquad + \frac{\Gamma_{S,2}-\Gamma_{S,1}}{\omega_S} \Big( 2\Gamma_{S,2} \omega_S \omega_N + (\Gamma_{S,2}^2 - \omega_S^2)\Gamma_{N,2} \Big) \bigg]
\end{aligned}
\end{equation}

Lifting $\Gamma_1 = \Gamma_2$ therefore leaves the form of the slow-species equation of motion, Equation~\ref{xe_new_eom_intro}, unchanged: it alters the values of $a$, $\delta\omega$, $R_z$ and $\delta\Gamma_{N,2}$, and activates $\delta a$ and $\delta\Gamma_{N,1}$, which vanish when the slow species relaxes isotropically. Because the main-text results are written in terms of $\Gamma_{N,1}$, $\Gamma_{N,2}$ and these six parameters, they hold as written once Equation \ref{app_t1t2_expanded_parameters} is substituted to first order in $\lambda_N$ and $r_N$, or by using Equations \ref{app_t1t2_xe_parameters} and \ref{app_t1t2_rb_parameters} for an all-orders expression.

\section{The Impulse Effects of Non-Equilibrium Rb} \label{section-impulse-effects}

Sudden shifts to the environment are frequently utilized in co-magnetometer experiments, such as turning a pumping laser on/off, applying a $\pi$ pulse to the alkali polarization \cite{limes2018comagnetometry}, and so on. When these sudden shifts occur, the alkali polarization $\vec{S}$ can be temporarily out-of-equilibrium by a dramatic amount, and as it relaxes back it delivers an effective net impulse onto the noble gas species $\vec{N}$. While not an explicit strength of the adiabatic approach, these types of impulses can be accounted for within the adiabatic regime, as these impulse effects end up being proportional to the already existing couplings we have computed such as $\delta \omega(\vec{N}), a(\vec{N})$.

We can capture the effect of a sudden impulse by the time integral of the rubidium's deviation from equilibrium, which the linearized dynamics gives in closed form. Because the rates in Equation~\ref{rb_eom} are defined with $Q(|\vec{S}|)$ on the left-hand side, the fast species relaxes at $\Gamma_S/Q$, and every impulse integral carries an overall factor of $Q$. Since $|\vec{S}|$ changes during the transient, $Q$ is not constant, but in Equation \ref{rb_eom} the nonlinearity appears only on the left-hand side by the time derivative,  while the right-hand side is linear in $\vec{S}$. This allows us to treat the averaged impulse of rubidium exactly. \footnote{We assume here that spin-exchange is large enough such that a spin-temperature distribution is sufficiently held throughout the entire decay. Presumably, this formula can be altered for experiments with alternate decay paths, such as asserting low polarization ($Q=6$) or by modeling the hyperfine distribution during decay in more detail}

\begin{equation} \label{impulse_identity}
\begin{aligned}
    & \vec{F} \equiv Q(|\vec{S}|)\, \vec{S}, \qquad
    \frac{d}{dt}\vec{F} = \left( \vec{\Omega}\times - \Gamma_S \right) \left( \vec{S} - \vec{S}^{(\text{eq})} \right) \qquad \vec{\Omega} = \omega_S \hat{z} + \lambda_N \vec{N}\\
    & \Longrightarrow \quad
    \int_0^\infty \left( \vec{S} - \vec{S}^{(\text{eq})} \right)_i dt = \left( \Gamma_S - \vec{\Omega}\times \right)^{-1}_{ij} \delta\vec{F}(0)_j,
    \qquad \delta\vec{F}(0) \equiv \vec{F}(0) - \vec{F}^{(\text{eq})}
\end{aligned}
\end{equation}

Integrating over the transient expresses the integrated deviation of $\vec{S}$ entirely in terms of the change in $\vec{F}$ between its initial and equilibrium values. The dependence on $Q$ enters only through the endpoints of the transient, both of which are known, and no assumption about $Q$ along the trajectory is needed.

\begin{equation} \label{impulse_integral_explicit}
    \int_0^\infty \left( \vec{S} - \vec{S}^{(\text{eq})} \right) dt
    = \frac{\hat{\Omega} \cdot \delta \vec{F}(0)}{\Gamma_S}\, \hat{\Omega}
    + \frac{\Gamma_S\, \delta \vec{F}^{\perp \Omega}(0) + \vec{\Omega} \times \delta \vec{F}(0)}{\Gamma_S^2 + \Omega^2},
    \qquad \delta \vec{F}^{\perp \Omega} \equiv \delta \vec{F} - (\hat{\Omega} \cdot \delta \vec{F})\, \hat{\Omega}
\end{equation}

We may evaluate the result of this average impulse onto the slow species to first order in $\lambda_N$. We define the impulse shifts to rubidium according to the decomposition of its components with respect to $\hat{z}$ and the current direction of $\vec{N}$, as outlined by Equation \ref{simple_eq} (i.e $\delta F_{\perp}, \delta F_{||}, \delta F_z$). Assuming that $r_S \sim 0$ on the scale of a rubidium impulse, we may express the impulse onto xenon by $\Delta \phi$ and $\Delta \theta$, where $\phi$ is the angle in the transverse plane we have already defined, and $\theta$ is the angle at which the xenon magnetization sits from $\hat{z}$:

\begin{equation} \label{impulse_observables}
\begin{aligned}
\Delta \phi = \lambda_S \bigg[
& \frac{\delta F_z}{\Gamma_S}
\left( 1 - \frac{\omega_S\, \lambda_N N_z}{\Gamma_S^2 + \omega_S^2} \right)
 - \frac{N_z}{N_r} \frac{\Gamma_S\, \delta F_{||} - (\omega_S + \lambda_N N_z)\, \delta F_{\perp}}{\Gamma_S^2 + (\omega_S + \lambda_N N_z)^2}
 + \frac{\lambda_N N_r}{\Gamma_S^2 + \omega_S^2}
\left( \frac{\omega_S\, \delta F_{||}}{\Gamma_S} + \delta F_{\perp} \right) \bigg] \\
\Delta \theta = \lambda_S \bigg[
& \frac{\Gamma_S\, \delta F_{\perp} + (\omega_S + \lambda_N N_z)\, \delta F_{||}}{\Gamma_S^2 + (\omega_S + \lambda_N N_z)^2}
 - \frac{\lambda_N N_r\, \delta F_z}{\Gamma_S^2 + \omega_S^2} \bigg]
\end{aligned}
\end{equation}

For the case of a $\pi$ pulse on the fast species to flip its $z$ component, we get $\delta S_z = -2 S_z^{(\text{eq})}$. We assume we are able to flip only the $z$ component and flip no other transverse components. Note that $\pi$-pulses preserve $|\vec{S}|$ so long as they are done quickly, so $\delta \vec{F} = Q(|\vec{S}^{(\text{eq})}|)\, \delta \vec{S}$. Equation \ref{impulse_observables} gives the resulting impulses:

\begin{equation} \label{impulse_pi_pulse}
    \Delta \phi = -\frac{2\, Q(|\vec{S}^{(\text{eq})}|)}{\Gamma_S}\, \delta \omega(\vec{N}), \qquad
    \Delta \theta = \frac{2\, Q(|\vec{S}^{(\text{eq})}|)}{\Gamma_S}\, a(\vec{N})\, N_r
\end{equation}

where $a(\vec{N}), \delta \omega(\vec{N})$ are the interaction terms already present in the slow-species equation of motion. Since every parameter of Equation~\ref{xe_new_eom_intro} is linear in $\vec{S}^{(\text{eq})}$, the $\pi$ pulse impulsively applies $-2Q/\Gamma_S$ times the entire fast-species-mediated interaction: the frequency shift, radiation damping, and pumping terms are all reversed for an effective duration $Q/\Gamma_S$, or equivalently switched off for $2Q/\Gamma_S$. This holds for the optically pumped part of $\vec{S}^{(\text{eq})}$. The transverse equilibrium driven by back-pumping, $\propto r_N N_r$, is not reversed by a flip of $S_z$; in the dark, where it is the entire transverse equilibrium, a longitudinal flip alone therefore does not cancel $a(\vec{N})$ or the $S_{||}$ contribution to $\delta\omega(\vec{N})$ (Section~\ref{section-dark-motion}). For a periodic train of flips at rate $\Gamma_\pi$, applying Equation~\ref{impulse_identity} over one period gives the time-averaged polarization exactly, in terms of the polarization $s_-$ just before each flip:

\begin{equation} \label{impulse_pulse_train}
    \langle S_z \rangle = S_z^{(\text{eq})} - \frac{2\Gamma_\pi}{\Gamma_S}\, Q(s_-)\, s_-
    \;\approx\;
    \begin{cases}
        S_z^{(\text{eq})} \left( 1 - 2 Q(S_z^{(\text{eq})})\, \Gamma_\pi / \Gamma_S \right), & \Gamma_\pi \ll \Gamma_S/Q \\[2pt]
        S_z^{(\text{eq})}\, \Gamma_S^2 / \left( 12\, Q(0)^2\, \Gamma_\pi^2 \right), & \Gamma_\pi \gg \Gamma_S/Q
    \end{cases}
\end{equation}

For slow trains, each pulse acts independently, and $a(\vec{N})$ and $\delta \omega(\vec{N})$ are weakened by the factor $1 - 2Q\Gamma_\pi/\Gamma_S$, with $Q$ evaluated at the equilibrium polarization. For fast trains, the rubidium never strays far from zero polarization, so $Q \rightarrow Q(0)$, and the residual polarization falls off as $\Gamma_\pi^{-2}$. These limits apply to the contributions driven by $S_z$; when $\Gamma_\pi \gtrsim \Gamma_S/Q$, the transverse contributions relax as a damped precession and are reduced differently.

The same reasoning applies to sudden switches in pump state, such as the dark-time measurements of Section~\ref{section-dark-motion}. When the pump laser is turned off, the fast species relaxes at the dark rate $\Gamma_S^{\text{dark}}$ from its pumped polarization $S_0$ to nearly zero, delivering a total phase shift of $+Q(S_0)\,\delta \omega /\Gamma_S^{\text{dark}}$ to the xenon before it settles. When the pump laser is turned back on, the rubidium recovers at the faster bright rate $\Gamma_S = \Gamma_S^{\text{dark}} + \Gamma_P$, resulting in an opposite phase shift $-Q(S_0)\,\delta \omega /\Gamma_S$. The two transients run between the same two values of $\vec{F}$ in the light and the small back-pumped value in the dark, but in opposite directions, so $\delta\vec{F}$ has equal magnitude and opposite sign in each. To leading order, neglecting the dark-time polarization, the net phase shift is therefore $Q(S_0)\,\delta\omega\,(1/\Gamma_S^{\text{dark}} - 1/\Gamma_S)$. For the values in Table~\ref{tab:wide_parameters}, with $Q(0.88) \approx 4.25$ for $^{87}$Rb \cite{Appelt1998theory, Happer1977spinexchangedecay}, this evaluates to $|\Delta \phi| \approx 3.4$~mrad. For a $T$ second dark time, this appears as a $(540/T)~\mu\text{Hz}$ shift in a dark-time measurement of the xenon frequency. This is large enough to matter for precision measurements, but its $1/T$ scaling makes it straightforward to identify and systematically remove by varying the dark time.

The most notable result of these impulse calculations is that no new parameters need to be defined in order to account for them. A repeating source of impulses can be accounted for by a re-scaled $\delta \omega$ and $a$, while the effect of a single impulse can be written out in terms of these parameters as well. This result also allows for accurate predictions that fully describe the effect of a fast-species pulse without having to re-derive the linearized dynamics each time.

\newpage
\begin{acknowledgments}
This material is based upon work supported by the National Science Foundation under Grant No.~PHY-2443614.
The authors used Claude (Anthropic, Claude Opus 5.5) to assist with analytic derivations. All results were reviewed and verified by the authors, who take full responsibility for the content.
\end{acknowledgments}
\bibliography{references}
\end{document}